\documentclass[3p]{elsarticle}
\usepackage{amsmath,amssymb,amsthm,amsfonts}
\usepackage{natbib}
\usepackage{tcolorbox}
\usepackage[font=footnotesize,labelfont=bf]{caption}
\usepackage{float}
\usepackage{tikz}
\usetikzlibrary{arrows.meta,calc}
\usepackage[framemethod=tikz]{mdframed}
\usepackage{todonotes}
\usepackage{bold-extra} 
\usepackage{graphicx,wrapfig, caption}
\usepackage{sectsty}
\usepackage{pgfplots}
\usepackage[mathscr]{euscript}

\usepackage[colorlinks=true, allcolors=blue]{hyperref}
\usepackage{enumitem} 
\usepackage{soul}
\usepackage{empheq}
\usepackage{sidecap}
\usepackage{xcolor}
\usepackage{multirow}
\usepackage{graphbox}
\usepackage{booktabs}
\usepackage{longtable}
\usepackage{verbatimbox}
\usepackage{array}
\usepackage{fancyhdr}
\usepackage{booktabs}
\usepackage{tabularx}
\usepackage{subcaption}
\usepackage{bm}

\definecolor{addblue}{RGB}{4, 51, 255}

\definecolor{editred}{RGB}{210, 0, 0}

\definecolor{editgreen}{RGB}{0, 140, 60}

\graphicspath{{figures/}}
\newcolumntype{M}[1]{>{\centering\arraybackslash}m{#1}}
\newcolumntype{N}{@{}m{0pt}@{}}
\newcommand*\widefbox[1]{\fbox{\hspace{2em}#1\hspace{2em}}}

\numberwithin{equation}{section}
\usepackage{color}
\usepackage{float}
\def\myspace{\vspace{-7pt}}

\providecommand{\bfzero}{\mathbf{0}}

\providecommand{\sgrad}{\nabla_{\!s}}
\providecommand{\Isurf}{\mathbf{I}_{s}}

\providecommand{\sigL}{\boldsymbol{\sigma}_{L}}
\providecommand{\bSig}{\boldsymbol{\Sigma}}
\providecommand{\vtil}{\tilde{\mathbf{v}}}

\providecommand{\phitil}{\tilde{\phi}}

\providecommand{\Swall}{\partial\mathcal{S}_i}
\providecommand{\Pint}{\mathcal{P}_{\rm int}}
\providecommand{\Pext}{\mathcal{P}_{\rm ext}}
\providecommand{\dVR}{\,dV_{\rm R}}
\providecommand{\dAR}{\,dA_{\rm R}}
\providecommand{\patch}{\mathcal{A}}
\providecommand{\Cpart}{\mathcal{C}}

\let\caronaccent\v

\newcommand{\bfb}{{\bf b}}%
\newcommand{\bfC}{{\bf C}}%
\newcommand{\bff}{{\bf f}}\newcommand{\bfF}{{\bf F}}%
\newcommand{\bfg}{{\bf g}}%
\newcommand{\bfj}{{\bf j}}%
\newcommand{\bfk}{{\bf k}}%
\newcommand{\bfn}{{\bf n}}\newcommand{\bfN}{{\bf N}}%
\newcommand{\bfo}{{\bf o}}%
\newcommand{\bfP}{{\bf P}}%
\newcommand{\bfQ}{{\bf Q}}%
\newcommand{\bft}{{\bf t}}%
\newcommand{\bfu}{{\bf u}}%
\newcommand{\bfv}{{\bf v}}%
\newcommand{\bfx}{{\bf x}}\newcommand{\bfX}{{\bf X}}%
\newcommand{\bfy}{{\bf y}}%
\newcommand{\bfbeta}{\boldsymbol{\beta}}%
\newcommand{\bfnu}{\boldsymbol{\nu}}%
\newcommand{\bfxi}{\boldsymbol{\xi}}%
\newcommand{\bfpi}{\boldsymbol{\pi}}%
\newcommand{\bfchi}{\boldsymbol{\chi}}%
\newfont{\tenbfit}{cmmib10}%
\newfont{\svnbfit}{cmmib8}%
\newfont{\tenbfsl}{cmbxti10}
\newfont{\mmit}{cmmi10}
\newfont{\smit}{cmmi9}
\newfont{\bfMit}{cmmi5}
\newfont{\tenbbb}{msbm10}%
\newfont{\svnbbb}{msbm8}%
\newfont{\tenssit}{cmssqi8 at 10pt}%
\newfont{\svnssit}{cmssqi8 at 7pt}%
\newfont{\gothic}{eufm10}%
\newfont{\sgothic}{eufm7}%

\newcommand{\pards}[2]{\mbox{$\dfrac{\partial #1}{\partial {#2 }}$}}

\newcommand{\vvs}{\mskip1mu}
\newcommand{\Blj}{\mbox{$\Big[\kern-0.275em\Big[$}}
\newcommand{\Brj}{\mbox{$\Big]\kern-0.275em\Big]$}}

\newcommand{\id}{{\bf 1}}

\newcommand{\Div}{\hbox{\rm Div}\mskip2mu}                                      

\newcommand{\divx}{\text{div}\vvs}                   
\newcommand{\x}{\bfx}

\newcommand{\F}{\bfF}

\renewcommand{\v}{\bfv}%

\let\v\caronaccent 

\begin{document}

\title{Elasticity-mediated Phase Separation in Fluid-Saturated Soft Materials: A Sharp-Interface Theory}

\author[UNH]{Mrityunjay Kothari\corref{cor1}}
\ead{mrityunjay.kothari@unh.edu}
\cortext[cor1]{Corresponding author}
\address[UNH]{Department of Mechanical Engineering, University of New Hampshire, Durham, NH 03820, USA}

\begin{abstract}
Fluid-saturated soft materials consist of an elastic polymer network permeated by a liquid. 
When subjected to a thermal quench, the dissolved liquid can undergo phase separation, nucleating droplets that must deform the surrounding network to grow. 
This process couples phase separation to finite elasticity, liquid transport, irreversible network damage, and long-range interactions between droplets, making a predictive theoretical description challenging. 
We develop a thermodynamically consistent, finite-strain sharp-interface theory for elasticity-mediated phase separation in fluid-saturated soft materials. 
Using the Principle of Virtual Power and the laws of thermodynamics, the framework integrates nonlinear elasticity, thermodynamics of mixing, liquid transport, interfacial energy, and stretch-history-dependent, distributed network damage into a unified continuum formulation, naturally yielding the equations governing the evolution of such a system.
To accommodate extreme stretches, as droplets can grow to over 100 times their initial radius, we introduce an adaptive analytical--computational mapping that utilizes an intermediate state of spherical expansion to prevent severe mesh distortion. 
To demonstrate the capabilities of the framework, we simulate representative configurations motivated by experiments, including droplet growth in an elastically homogeneous matrix, cyclic shrinking and regrowth under applied uniaxial load, and elasticity-driven ripening in a composite-stiffness sample. 
Our results show strong qualitative and, where applicable, quantitative agreement with experimental observations. 
We further apply the model to investigate how external tractions alter ripening kinetics, showing that applied loads modulate ripening rates primarily by altering the diffusion geometry. 
This work establishes a comprehensive finite-deformation modeling framework for studying elasticity-mediated phase separation in soft materials.

\end{abstract}

\maketitle

\section{Introduction}\label{introduction}

Phase separation of a fluid mixture confined within an elastic solid arises across synthetic polymer gels, living cells, and soft geological media.
Whenever droplets or bubbles of the separating phase exceed the mesh or pore size of the host solid, further growth requires deforming the surrounding matrix, so that solid elasticity directly enters both the thermodynamics and kinetics of phase separation.
In polymer gels, this elasticity-mediated phase separation produces monodisperse droplet populations whose size is tunable through the cross-link density \citep{style2018liquid}, as well as bicontinuous microstructures with a stiffness-controlled characteristic length scale \citep{fernandezrico2024elastic, oudich2026phase}.
In biological cells, biomolecular condensates such as P granules behave as liquid droplets \citep{brangwynne2009germline} that grow by phase separation inside the cytoskeletal network, and nuclear condensates coarsen anomalously slowly within the chromatin network \citep{lee2021chromatin}, which can mechanically arrest coalescence and ripening \citep{zhang2021mechanical}.
A related interplay governs methane bubble growth in soft cohesive sediments, where gas expansion deforms and ultimately fractures the surrounding medium \citep{boudreau2012physics}.
All these examples describe a fluid phase growing inside a solid medium, which tries to resist the deformation through elasticity and leads to a competition between driving forces that favor phase separation and ones that resist it.

In a pioneering experimental work, a model system introduced by \citet{style2018liquid} cleanly isolates the role of network elasticity: a silicone matrix is saturated with fluorinated oil at an elevated temperature and subsequently quenched, lowering the oil solubility and driving droplet nucleation and growth \citep{style2018liquid,rosowski2020elastic}.
Once a droplet outgrows the network mesh, it expands by pushing the polymer chains aside and eventually reaches a stable size.
Experiments show that the droplet number density scales linearly with the matrix's Young's modulus and is insensitive to the initial supersaturation of the matrix \citep{style2018liquid}, while network stresses can suppress nucleation well inside the nominal miscibility gap \citep{rosowski2020elastic}.
Furthermore, if the matrix contains a stiffness gradient, elastic stresses drive solvent transport from droplets in stiffer regions to those in softer regions \citep{rosowski2020elastic}.
This \textit{elastic ripening} can proceed far faster than capillarity-driven Ostwald ripening \citep{rosowski2020elastic} and can even reverse its direction, causing larger droplets in stiff regions to shrink and feed smaller droplets in soft regions \citep{rosowski2020reverse}.

This problem has received significant attention in recent years, and considerable progress has been made in model-led understanding of how elasticity influences the stability landscape, equilibrium droplet size, and \textit{effective} transport dynamics \citep{kothari2020effect, vidalhenriquez2021cavitation, vidalhenriquez2020theory, ronceray2022liquid, rosowski2020reverse, kothari2023crucial} in synthetic systems.
Prior theoretical efforts, including our own, have largely idealized each droplet as an isolated sphere growing in a matrix, which interacts with other droplets only through dilute concentration fields in the matrix, to facilitate analytical tractability. 
The effect of elasticity is thus, \textit{a priori}, reduced to the pressure acting on the spherical cavity.
Such a description cannot represent droplets that deform under an applied load, grow in a matrix of nonuniform stiffness, or interact mechanically with their neighbors, even though pressurized cavities in nonlinear elastic solids are known to interact with one another and with nearby material interfaces \citep{saeedi2025elastic,saeedi2025push,saeedi2026effect}.
Additionally, the damage that droplet growth leaves in the surrounding network has received little attention.
Experiments show that this damage is distributed around the droplet rather than localized as a fracture \citep{kim2020extreme}, yet existing models account for it, if at all, through the pressure--size relation of a single spherical cavity and not as a physically motivated progressive, history-dependent damage field.
It is worth noting another type of phase separation, which occurs via spinodal decomposition and leads to two phases with bicontinuous morphologies, has received attention recently through continuum-scale models \citep{qiang2024nonlocal,mannattil2025theory,oudich2026phase,paulin2026dynamics}; this process is distinct from the nucleation and growth of droplets, which will be the focus of the current work.

Elasticity-mediated phase separation involves a confluence of liquid transport, finite deformation of the network, interfacial energy, and network damage that are intricately coupled, making it necessary to describe them together at the scale of individual droplets.
Our goal in this work, therefore, is to develop a thermodynamically consistent, finite-strain sharp-interface framework for elasticity-mediated phase separation that resolves the stresses and deformation of the matrix, the liquid concentration field, and the network damage around every droplet, without restriction to one-dimensional or spherically symmetric settings.
The theory is formulated in three dimensions for arbitrary loading and arbitrary distributions of material properties; to the best of our knowledge, no such framework exists in the literature.
We confine our attention to phase separation by nucleation and growth, and we do not model the nucleation event itself.
The theory describes growth from seeds, and we place stress-free, liquid-filled cavities of elastocapillary size in the matrix with a number density that follows the measurements of \citet{style2018liquid}.

The contributions of this work are threefold.
First, we develop a sharp-interface continuum theory in which each droplet is a distinct liquid domain separated from the matrix by an interface that stores surface energy.
The force balances in the matrix, on the interfaces, and in the droplets follow from the Principle of Virtual Power \citep{germain1973method}, together with a microforce balance governing network damage, and the constitutive relations and the admissible transport laws follow from the first and second laws of thermodynamics rather than being prescribed ad hoc.
Crucially, the theory places no restriction on the shape, number, or spacing of the droplets, and it therefore extends the spherically symmetric energetics of \citet{kothari2020effect} to non-spherical droplets, to applied loads, and to several droplets that exchange liquid through the matrix.
Second, we introduce a computational approach for the extreme stretches that arise as a droplet grows from its seed: the deformation is split into an analytical spherical expansion about each droplet and a finite-element correction, and the analytical part is reset as the droplet grows or shrinks, so that one mesh of fixed connectivity follows several droplets through growth, shrinkage, and dissolution back to their seeds.
Third, we use the framework to show how the damage left by a growing droplet affects its later shrinkage and regrowth, and how an applied load changes the rate of elastic ripening across a stiffness interface.

Network damage is described by a field that depends on the largest stretch each material point has experienced \citep{vernerey2018statistical}, so that the matrix retains a record of earlier droplet growth.
We specialize the framework to a Flory--Rehner network \citep{flory1943statistical} with stretch-history-dependent local damage, Flory--Huggins mixing of the liquid with the network, and a constant interfacial energy.
We solve the resulting coupled boundary-value problems using the finite-element method for spherically symmetric and axisymmetric geometries implemented in \texttt{FEniCSx} \citep{BarattaEtal2023, ScroggsEtal2022, BasixJoss, AlnaesEtal2014, stewart2025, anand2025}.
We apply the framework to three configurations motivated by experiments \cite{style2018liquid, rosowski2020elastic, kim2020extreme}: growth of a single droplet in a homogeneous matrix, shrinkage and regrowth of a droplet under uniaxial load, and ripening of several droplets across a stiffness interface.
Our choice of simulating 3D axisymmetric cases is not a limitation of the framework but a computational choice made for the scope of the current work.
The simulations capture the key trends observed in these experiments.

The paper is organized as follows.
In \S2 we develop the sharp-interface theory, and in \S3 we specialize it to a chosen set of free energies to obtain the governing equations.
In \S4, we discuss the saturation equilibrium of the matrix.
Numerical implementation of the framework is discussed in \S\ref{benchmarking} followed by application to a suite of representative cases in \S\ref{s6:cases} motivated by the experiments of \citet{style2018liquid}, \citet{kim2020extreme}, and \citet{rosowski2020elastic}: single-droplet growth in an unloaded homogeneous matrix, growth and cyclic regrowth under uniaxial tension and compression, and elastic ripening across a stiffness interface.
We conclude with \S\ref{conclusions}.
The appendices present the general Principle of Virtual Power (\ref{app:pvp}), the global free-energy imbalance (\ref{app:imbalance}), the sensitivity to the damage parameters (\ref{app:sensitivity}), the surface divergence of the referential surface stress (\ref{app:surf}), the weak form and its discretization (\ref{app:weak}), and the intermediate configuration of the axisymmetric problems (\ref{app:numerics}).

\section{Theoretical Framework}
In this section we develop a sharp-interface theory for the spatiotemporal evolution of phase separation inside a super-saturated hyperelastic matrix.
This treatment is for phase separation that proceeds by nucleation and growth, where 
the separating liquid forms droplets whose final size is much larger than the mesh size of the network and the droplets exclude the network.

\subsection{Problem Statement}
\begin{wrapfigure}[15]{r}{8cm}
\myspace \myspace \myspace \myspace
\centering
 \vspace{-15pt} \myspace
    \includegraphics[width=8cm]{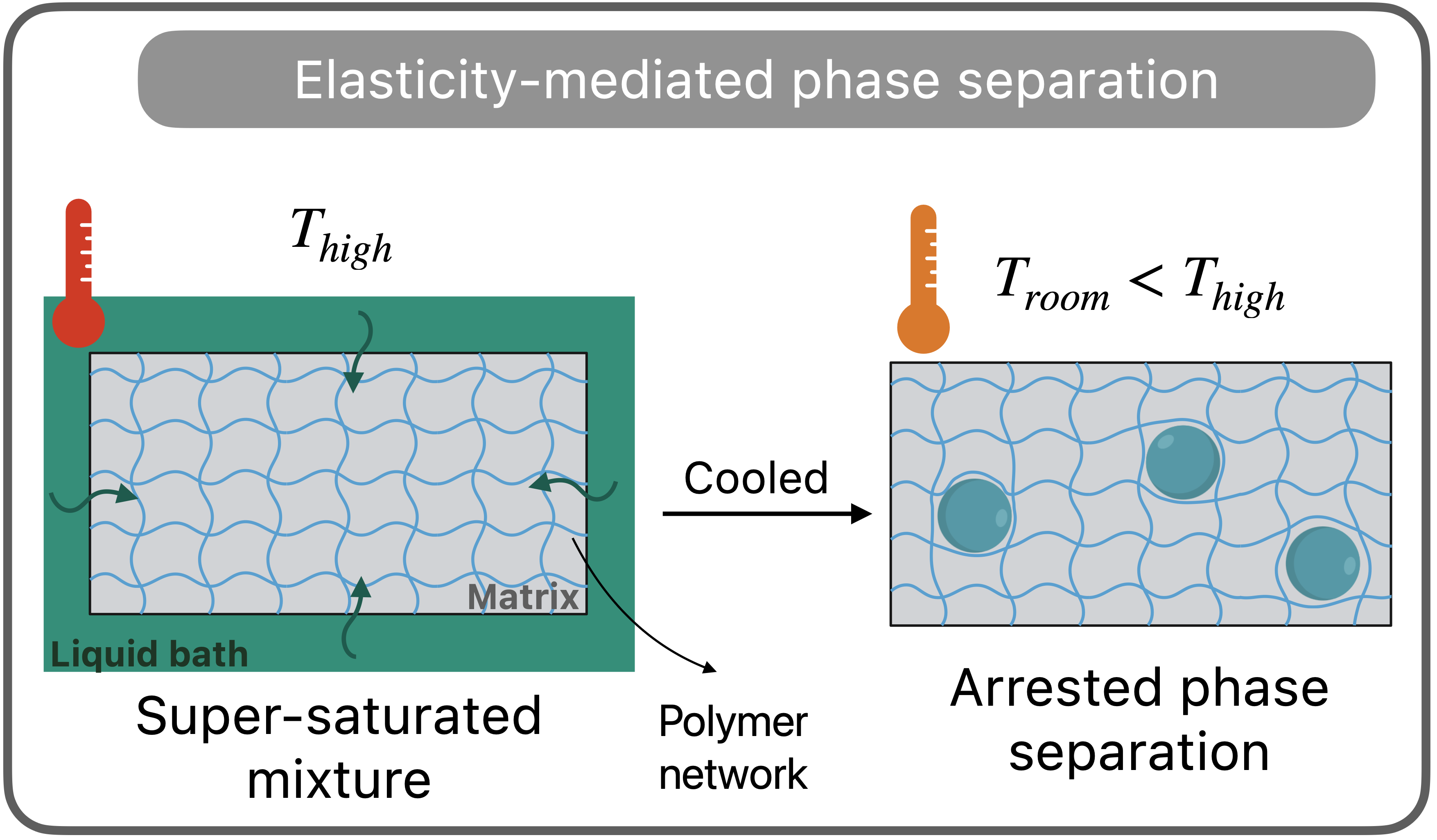}
    \caption{Problem setup (schematic, not to scale). Left: an elastic matrix, a cross-linked polymer network, is immersed in a liquid bath at an elevated temperature $T_{\rm high}$ until it is saturated with the liquid. Right: quenching to $T_{\rm room} < T_{\rm high}$ lowers the solubility of the liquid, and the supersaturated matrix phase separates into liquid droplets that grow by pushing the network aside.}\label{fig:problem_statement}
\end{wrapfigure}

We consider an elastic matrix occupying the domain $\Omega_{\rm R}$ that is immersed in a bath of liquid at an elevated temperature, $T_{\rm high}$, and held there until the matrix is fully saturated with the liquid.
We denote the saturation volume fraction at $T_{\rm high}$ by $\phi_{sat}(T_{\rm high}) = \phi_0$.
The liquid-saturated matrix is now quenched to $T_{\rm room}$, which lowers the solubility of the liquid in the matrix to $\phi_{sat}(T_{\rm room}) < \phi_0$.
The now-supersaturated mixture responds to quenching by undergoing phase separation to lower its energy, leading to nucleation of droplets inside the elastic matrix.
As the droplets grow in size, they continue to exclude the matrix, i.e., they grow by \textit{pushing the network aside}. 
We will develop a thermodynamically consistent theory for modeling the process of growth and subsequent dynamics of phase separation in the elastic matrix under arbitrary external loading.
\subsubsection{Assumptions and Limitations}
In keeping with the experimental observations discussed in the introduction, we make the following assumptions:
\begin{itemize}
	\item We do not model the process of nucleation. However, the process of nucleation does remain critical to the number of droplets that emerge and, by extension, their size. Following the pioneering experimental work of \citet{style2018liquid}, we assume that the number density of droplets varies linearly with the stiffness and use values from their experiments, unless specified otherwise.
	\item We seed the matrix with stress-free liquid-filled cavities that serve as the initial seeds from which the growth takes place, with number densities of droplets taken from \citet{style2018liquid}. 
We reason that the droplets first start to feel the effects of the network stiffness at the elastocapillary length scale. Therefore, the radius of a stress-free seed is taken to be the elastocapillary length $\gamma/(E/3)$ of the matrix \citep{style2017elastocapillarity}, where $\gamma$ is the surface energy of the interface, $E$ is the Young's modulus of the dry network, and $G = E/3$ is its shear modulus.
	\item The network and the liquid are each incompressible, so the matrix changes volume only by taking up or releasing liquid. 
	\item We do not model heat transfer; the process is taken to be isothermal.
	\item The final size of the cavities may be over 100 times the elastocapillary length. Thus, it is inevitable that the network undergoes irreversible damage as it is stretched: it loses load-bearing strands, and the lost strands do not reform. Yet, this process does not show fracture \citep{style2018liquid, kim2020extreme}; it only shows diffuse damage around the droplets. We capture this behavior by a local damage model; the general framework nevertheless retains the gradient of damage, so that it also admits gradient-damage models.
\end{itemize}


\label{theory}

\subsection{Kinematic Descriptors}\label{kinematic_descriptors}

We develop our theory in a referential setting over the domain $\Omega_{\rm R}$ with an external boundary $\partial \Omega$.
The domain comprises a solid matrix permeated by liquid, together denoted by $\Omega_m$, and $K$ embedded droplets $\Omega_i$, each bounded by its interface $\partial\mathcal{S}_i$.
The deformation $\bfchi (\bfX, t)$ gives the position at time $t$ of the material point $\bfX$ in $\Omega_m$.

The theory is based on the following kinematic descriptors:\,$\{\bfchi,\F,\phi,\nabla\phi,d,\nabla d\}$\footnotemark. 
Here, $\F \coloneqq \nabla \bfchi$ is the deformation gradient, with $\nabla$ the gradient with respect to $\bfX$, and $\phi \in [0,1) $ is the volume fraction of liquid in the swollen matrix, defined as the volume of liquid per unit current volume of the swollen mixture.
To describe the damage of the network we add a scalar field $d(\bfX,t)\in[0,1)$, the fraction of load-bearing strands lost at $\bfX$. 
The aim of the theory is to solve for $\{\bfchi, \phi, d\}$.

To describe swelling of the incompressible matrix due to liquid uptake, we adopt a Kr\"oner--Lee multiplicative decomposition \citep{kroner1959allgemeine,Lee1969} of the deformation gradient $\bfF$ into elastic and swelling parts $\bfF^{\rm e}$ and $\bfF^{\rm s}$ as
\begin{equation}\label{kroner-lee}
	\bfF = \bfF^{\rm e}\bfF^{\rm s}, \quad \text{with}	\quad J \equiv \det{\bfF}, \quad J^{\rm e}\equiv \det{\bfF^{\rm e}} =1, \ \text{and} \ J^{\rm s}\equiv\det{\bfF^{\rm s}} >0.  
\end{equation}

In this work, we will consider isotropic swelling, $\F^{\rm s} = (1+m(\phi))^{1/3} \id$, where $m$ is the liquid volume per unit reference (dry) matrix volume and $\phi$ is the liquid volume per unit deformed swollen matrix volume.
These quantities are related to the swelling volume ratio $J =J^{\rm s} = \det \F^{\rm s}$ by
$J = 1 + m = \frac{1}{1-\phi}$.
Accordingly, the initial swelling ratio is denoted by $J_0 = 1/(1-\phi_0)$.

To describe the droplet kinematics, we denote the current geometric volume enclosed by the interface $\partial\mathcal{S}_i$ as $V_i$,
\begin{equation}\label{V_i_def}
	V_i = -\frac{1}{3}\oint_{\Swall} \bfchi\cdot\bfn\,da = -\frac{1}{3}\oint_{\Swall} (\bfX+\bfu)\cdot J\bfF^{-\top}\bfN\dAR,
\end{equation}
where $\bfu$ denotes the displacement field, $\bfN$ denotes the unit reference normal on $\Swall$ pointing outward from the matrix into the droplet, and $\bfn$ denotes the corresponding unit normal in the current configuration, with the current and reference area elements related by $\bfn\,da = J\bfF^{-\top}\bfN\dAR$ (evaluated in the matrix at the interface).
The interface moves with the velocity $\bfv = \dot{\bfchi}$ of the solid network, using which the rate of change of the enclosed volume is
\begin{equation}\label{V_i_dot}
	\dot{V}_i = -\oint_{\Swall} \bfv\cdot\bfn\,da.
\end{equation}
\footnotetext{The liquid volumes of the droplets, $\bar{V}_i$ (\S\ref{mass_conservation}), are not chosen as kinematic variables because they cannot be varied independently of other kinematic descriptors. Regions enclosed by $\phi=1$ fully determine the droplet volumes.}


\subsection{Mass Conservation}\label{mass_conservation}
We assume that liquid is the only mobile component in the system. 
Since the liquid is assumed to be incompressible, its mass conservation can be treated as volume conservation.
For any subregion $\mathcal{B}$ in the bulk, the amount of liquid it contains can only change by flux of liquid, $\bfj$ (referential flux), through its boundaries.
Mathematically,
\begin{equation}
	\frac{d}{dt}\int_{\mathcal{B}}m \, dV_{\rm R} = -\int_{\partial \mathcal{B}}\bfj\cdot \bfN dA_{\rm R},
\end{equation}
which yields upon localization
\begin{equation}\label{mass_local}
	\dot{m} + \Div\bfj = 0 \quad \Longleftrightarrow \quad \frac{\dot{\phi}}{(1-\phi)^2} + \Div\bfj = 0 \qquad \text{in }\Omega_m.
\end{equation}

Since the sharp interface $\Swall$ stores no liquid, the liquid exiting the matrix across $\Swall$ enters the $i^{\text{th}}$ droplet directly. 
Denoting the volume of liquid inside the $i^{\text{th}}$ droplet by $\bar{V}_i$, we get
\begin{equation}\label{droplet_mass}
	\dot{\bar{V}}_i = \oint_{\Swall} \bfj\cdot\bfN\dAR.
\end{equation}

\subsection{Macro- and Microscopic Force Balances from the Principle of Virtual Power}\label{s2:pvp}
The Principle of Virtual Power (PVP) offers a systematic approach to obtain the macro- and microforce balances of a system and is especially useful for multiphysics problems, like the one at hand.
We will employ PVP in the style of \citet{germain1973method} to derive the force balances in matrix $\cup$ interface and in the droplet.

\noindent The two tenets of PVP are:
\begin{enumerate}
	\item \textit{The virtual power of all internal and external forces acting on any part of the system, for any admissible virtual motion, be null;}
	\item \textit{The internal virtual power be an objective quantity.}
\end{enumerate}
A key feature of PVP is that the internal and external virtual powers are assembled in generality, containing contributions from a virtual rate quantity corresponding to \textit{each} kinematic variable that we have chosen in \S\ref{kinematic_descriptors}.
The two tenets then determine which terms survive, combine together, or vanish.

In the current problem, both bulk and interface can store energies. 
Thus, our internal virtual power will also contain a surface power term, in addition to the familiar bulk power terms\footnote{In fact, for an even more general treatment, one can include volume, surface, line, \textit{and} point power terms in the internal virtual power, while postulating appropriate power conjugate forces. This may be warranted \textit{if} the system has physical mechanisms that require it. See \citet{steinmann2008boundary} for a discussion.}.

\paragraph{Remark.} With foresight about the form of surface energy we will choose later (no dependence on $\phi$ or $\nabla\phi$), and in the interest of keeping the presentation simple, we will drop some terms from the internal and external virtual powers that we know will not play a role in the current system.
However, a complete PVP treatment is instructive and insightful and, therefore, presented in \ref{app:pvp} for the interested reader.


\definecolor{dropblue}{RGB}{198,219,239}
\definecolor{dropdeep}{RGB}{107,174,214}
\definecolor{dropline}{RGB}{66,110,150}
\newsavebox{\geomTabBox}\newlength{\geomH}\newlength{\geomHa}\newlength{\geomHb}
\newlength{\geomTW}\newlength{\geomFW}\newlength{\geomU}\newlength{\geomS}
\expandafter\let\expandafter\geomStrip\csname strip@pt\endcsname

\newcommand{\geomTable}[2]{\begin{minipage}{#1}
\footnotesize
\renewcommand{\arraystretch}{#2}
\setlength{\tabcolsep}{4pt}
\begin{tabularx}{\linewidth}{@{}l >{\raggedright\arraybackslash}X@{}}
\toprule
Symbol & Meaning \\
\midrule
\multicolumn{2}{@{}l}{\textit{Domains and boundaries}}\\
$\Omega_{\rm R}$, $\partial\Omega$ & Reference domain (matrix and droplets) and its external boundary \\
$\Omega_m$ & Solid matrix permeated by liquid \\
$\Omega_i$ & $i^{\text{th}}$ droplet, $i=1,\dots,K$ \\
$\Swall$ & Interface of $\Omega_i$; moves with the network \\
$\mathcal B$ & Arbitrary subregion of the matrix \\
$\patch_{\rm R}$, $\partial\patch_{\rm R}$ & Interface patch contained in $\partial\mathcal B$, and its edge \\
$\Cpart$ & Part of a droplet bounded by $\patch_{\rm R}$ \\
\midrule
\multicolumn{2}{@{}l}{\textit{Points and motion}}\\
$\bfX$, $\bfchi(\bfX,t)$ & Material point of $\Omega_m$ and its current position \\
$\bfv=\dot{\bfchi}$ & Material velocity of the network \\
\midrule
\multicolumn{2}{@{}l}{\textit{Normals and projections}}\\
$\bfN$ & Unit reference normal on $\Swall$, from matrix into droplet; outward on $\partial\mathcal B$ \\
$\bfn$ & Current unit normal, $\bfn\,da=J\F^{-\top}\bfN\dAR$; $-\bfn$ points out of $\Omega_i$ \\
$\bfnu_{\rm R}$ & Unit tangent to the interface, normal to $\partial\patch_{\rm R}$, pointing out of $\patch_{\rm R}$ \\
$\Isurf$ & $\id-\bfN\otimes\bfN$, tangential projection \\
\midrule
\multicolumn{2}{@{}l}{\textit{Measures}}\\
$dV_{\rm R}$, $dA_{\rm R}$, $dL_{\rm R}$ & Reference volume, area, and length elements \\
$da$ & Current area element \\
$V_i$, $\bar V_i$ & Volume enclosed by $\Swall$; liquid volume in $\Omega_i$ \\
\midrule
\multicolumn{2}{@{}l}{\textit{Interface geometry}}\\
$J_\Gamma$ & $J\lvert\F^{-\top}\bfN\rvert$, current-to-reference area ratio \\
$\kappa$ & $-\operatorname{div}_s\bfn$, total curvature; positive for a convex droplet \\
\bottomrule
\end{tabularx}
\end{minipage}}
\begin{figure}[t]
\setlength{\geomTW}{0.55\textwidth}%
\setlength{\geomFW}{0.42\textwidth}%
\setlength{\geomU}{\dimexpr\geomFW*10/63\relax}%
\setlength{\geomH}{\dimexpr\geomU*102/10\relax}%
\sbox{\geomTabBox}{\geomTable{\geomTW}{1.0}}\setlength{\geomHa}{\dimexpr\ht\geomTabBox+\dp\geomTabBox\relax}%
\sbox{\geomTabBox}{\geomTable{\geomTW}{1.4}}\setlength{\geomHb}{\dimexpr\ht\geomTabBox+\dp\geomTabBox\relax}%
\setlength{\geomS}{\dimexpr1pt+0.4pt*\numexpr\geomH-\geomHa\relax/\numexpr\geomHb-\geomHa\relax\relax}%
\edef\geomStretch{\geomStrip\geomS}%
\ifdim\geomS<0.85pt
  \sbox{\geomTabBox}{\geomTable{\geomTW}{0.85}}%
  \setlength{\geomH}{\dimexpr\ht\geomTabBox+\dp\geomTabBox\relax}%
  \setlength{\geomFW}{\dimexpr\geomH*63/102\relax}%
  \ifdim\geomFW>\dimexpr0.97\textwidth-\geomTW\relax
    \setlength{\geomFW}{\dimexpr0.97\textwidth-\geomTW\relax}%
  \fi
  \setlength{\geomU}{\dimexpr\geomFW*10/63\relax}%
\else
  \sbox{\geomTabBox}{\geomTable{\geomTW}{\geomStretch}}%
\fi
\centering
\begin{minipage}[t]{\geomFW}
\vspace{0pt}\centering

\includegraphics{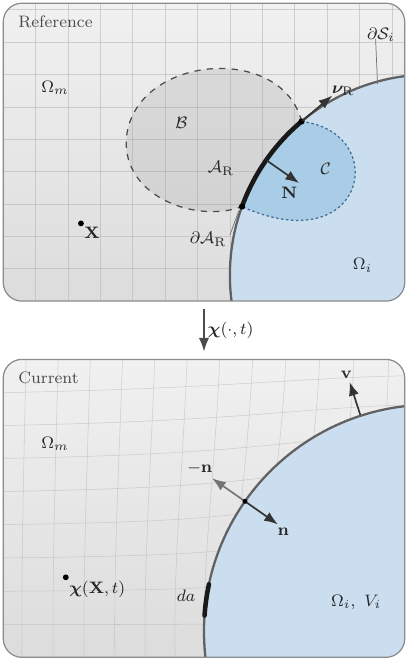}
\captionof{figure}{Section of the matrix $\Omega_m$, a droplet $\Omega_i$, and their interface $\Swall$ in the reference (top) and current (bottom) configurations. The subregion $\mathcal B$ of the matrix and the part $\Cpart$ of the droplet share the interface patch $\patch_{\rm R}$; the dots mark its edge $\partial\patch_{\rm R}$.}\label{fig:section}
\end{minipage}\hfill
\begin{minipage}[t]{\geomTW}
\vspace{0pt}\usebox{\geomTabBox}
\captionof{table}{Geometric notation. Quantities with subscript ${\rm R}$ are referential.}\label{tab:geometry}
\end{minipage}
\myspace\myspace
\end{figure}

\paragraph{PVP for matrix $\cup$ interface.}Let $\mathcal B$ denote any subregion of the matrix whose boundary $\partial\mathcal B$ may include a patch $\patch_{\rm R}$ of matrix--droplet interface in the reference configuration.
The interface moves with the matrix.
For a virtual velocity $\vtil$, a virtual rate $\phitil$ of the liquid volume fraction, and a virtual rate $\tilde d$ of the damage, the internal and external virtual powers are
\begin{align}
\Pint(\mathcal B\cup\patch_{\rm R})&=\underbrace{\int_{\mathcal B}\Big(\bfP:\nabla\vtil+\pi\,\phitil+\bfxi\cdot\nabla\phitil+\omega\,\tilde d+\boldsymbol{\varsigma}\cdot\nabla\tilde d\Big)\dVR}_{\text{volumetric}}+
\underbrace{\int_{\patch_{\rm R}}\bSig_{\rm R}:\nabla \vtil\,dA_{\rm R}}_{\text{patch}},\label{s2:PintB}\\
\Pext(\mathcal B\cup\patch_{\rm R})&=\begin{multlined}[t]\underbrace{\int_{\mathcal B}\Big(\bfb_{\rm R}\cdot\vtil+\alpha\,\phitil+\eta\,\tilde d\Big)\dVR}_{\text{volumetric}}+\underbrace{\int_{\partial\mathcal B\setminus\patch_{\rm R}}\bft_{\rm R}\cdot\vtil\dAR+\int_{\partial\mathcal B}\big(\zeta\,\phitil+\eta_{\partial\mathcal B}\,\tilde d\big)\dAR}_{\text{surface}}\\
+\underbrace{\int_{\patch_{\rm R}}\bfg_{\rm R}\cdot\vtil\,dA_{\rm R}+\oint_{\partial\patch_{\rm R}}\bff_{\rm R}\cdot\vtil\,dL_{\rm R}}_{\text{patch}} ,\end{multlined}\label{s2:PextB}
\end{align}
where $\bfP$ (Tensorial Stress), $\pi$ (Scalar Microstress), $\bfxi$ (Vector Microstress), $\omega$ (Damage Microforce), and $\boldsymbol{\varsigma}$ (Damage Microstress) are postulated as power conjugates to $\nabla\vtil$, $\phitil$, $\nabla\phitil$, $\tilde d$, and $\nabla\tilde d$, respectively \citep{fried1993continuum, gurtin1996generalized,fremond1996damage}, and $\bSig_{\rm R}$ (Surface Stress) is postulated as a power conjugate to $\nabla\vtil$ on the interface;
$\bfb_{\rm R}$ is a body force, $\alpha$ is a microforce, and $\eta$ is a microforce conjugate to $\{\vtil, \phitil, \tilde d\}$, respectively, all per unit reference volume; $\bft_{\rm R}$ is a traction on the matrix boundary excluding the surface patch, and $\zeta$ and $\eta_{\partial\mathcal B}$ are microscopic tractions conjugate to $\phitil$ and $\tilde d$, all per unit reference area; $\bfg_{\rm R}$ is the force per unit reference area that the droplet exerts on $\patch_{\rm R}$, which appears as a traction for the matrix--interface system; and $\bff_{\rm R}$ is the force per unit reference length that the rest of the interface exerts on $\patch_{\rm R}$ across its edge\footnote{We have implicitly assumed that there are no external body, surface, and line forces that expend power on $\nabla\phitil$, $\nabla\tilde d$, and $\nabla\vtil$. See \ref{app:pvp} for a more detailed derivation without these assumptions on the starting form of virtual powers.}.

\medskip

Noting that $\bfN$ is the reference normal, pointing outwards from the matrix--interface system, and $\bfnu_{\rm R}$ is the unit vector tangent to the reference interface, normal to the edge $\partial\patch_{\rm R}$, and pointing out of the patch (see Fig.~\ref{fig:section} and Table~\ref{tab:geometry}), we obtain the following from $\Pint = \Pext$,

\medskip

\begin{equation}\label{s2:identityB}
\begin{split}
0={}&-\int_{\mathcal B}\big(\Div\bfP+\bfb_{\rm R}\big)\cdot\vtil\dVR
+\int_{\partial\mathcal B\setminus\patch_{\rm R}}\big(\bfP\bfN-\bft_{\rm R}\big)\cdot\vtil\dAR\\
-&\int_{\mathcal B}\big(\Div\bfxi-\pi+\alpha\big)\,\phitil\dVR
+\int_{\partial\mathcal B}\big(\bfxi\cdot\bfN-\zeta\big)\,\phitil\dAR\\
-&\int_{\mathcal B}\big(\Div\boldsymbol{\varsigma}-\omega+\eta\big)\,\tilde d\dVR
+\int_{\partial\mathcal B}\big(\boldsymbol{\varsigma}\cdot\bfN-\eta_{\partial\mathcal B}\big)\,\tilde d\dAR\\
&+\int_{\patch_{\rm R}}\big(\bfP\bfN-\Div_s(\bSig_{\rm R}\Isurf)-\bfg_{\rm R}\big)\cdot\vtil\,dA_{\rm R}
+\int_{\patch_{\rm R}}(\bSig_{\rm R}\bfN)\cdot\partial_{\bfN}\vtil\,dA_{\rm R}
+\oint_{\partial\patch_{\rm R}}\big(\bSig_{\rm R}\bfnu_{\rm R}-\bff_{\rm R}\big)\cdot\vtil\,dL_{\rm R} ,
\end{split}
\end{equation}
where $\Isurf = \id - \bfN\otimes\bfN$, $\partial_{\bfN}\vtil=(\nabla\vtil)\bfN$ is the normal derivative, and $\Div_s$ is the surface divergence operator.
Since $\vtil$, $\tilde d$, and $\phitil$ can be prescribed arbitrarily in $\mathcal B$ and on its boundary, and $\partial_{\bfN}\vtil$ on $\patch_{\rm R}$ can be prescribed independently of $\vtil$ on $\patch_{\rm R}$, we obtain the following macroscopic and microscopic balances
\begin{subequations}\label{s2:balB}
\begin{align}
\Div\bfP+\bfb_{\rm R}&=\bfzero&&\text{in }\mathcal B &&\text{Balance of Lin. Mom.}\label{bolm}\\
\bfP\bfN&=\bft_{\rm R}&&\text{on }\partial\mathcal B\setminus\patch_{\rm R} &&\text{Cauchy's Law}\label{cauchy-law}\\
\Div\bfxi-\pi+\alpha&=0&&\text{in }\mathcal B &&\text{Microforce Balance (for $\phi$)}\label{freezing-evol}\\
\bfxi\cdot\bfN&=\zeta&&\text{on }\partial\mathcal B &&\text{Microscopic Traction (for $\phi$)}\label{s2:microtraction}\\
\Div\boldsymbol{\varsigma}-\omega+\eta&=0&&\text{in }\mathcal B &&\text{Microforce Balance (for $d$)}\label{s2:damagebalance}\\
\boldsymbol{\varsigma}\cdot\bfN&=\eta_{\partial\mathcal B}&&\text{on }\partial\mathcal B &&\text{Microscopic Traction (for $d$)}\label{s2:damagetraction}\\
\bfP\bfN&=\Div_{s}\bSig_{\rm R}+\bfg_{\rm R}&&\text{on }\patch_{\rm R} &&\text{Interface Force Balance}\label{s2:wallforce}\\
\bSig_{\rm R}\bfN&=\bfzero&&\text{on }\patch_{\rm R} &&\text{Tangential Surface Stress}\label{s2:Sigman}\\
\bSig_{\rm R}\bfnu_{\rm R}&=\bff_{\rm R}&&\text{on }\partial\patch_{\rm R} &&\text{Line Force}\label{s2:linelaw}
\end{align}
\end{subequations}
There are a few noteworthy observations. The surface stress expends no power on the normal derivative of the velocity \eqref{s2:Sigman}, and the force on the edge of the patch is the surface stress acting on the conormal \eqref{s2:linelaw}, which is the surface counterpart of Cauchy's law.
The damage microforce balance \eqref{s2:damagebalance} and its microscopic traction condition \eqref{s2:damagetraction} have the same structure as those for $\phi$; when the free energy does not depend on $\nabla d$, as in the specialization of \S\ref{s3:damage}, the balance is local and carries no boundary condition. 

The second tenet of PVP requires that $\Pint$ be objective under the transformation $\bfx^* = \bfy(t) + \bfQ(t)(\bfx - \bfo)$, where $\bfx=\bfchi(\bfX,t)$ is the current position, $\bfy(t)$ is a translation, $\bfo$ is a fixed origin, and $\bfQ(t) \in \mathrm{SO}(3)$ is an orthogonal rotation matrix, which gives the following transformation rules:
\begin{subequations}\label{s2:obj}
\begin{align}
		\bfP^{*} =& \ \bfQ \bfP, \quad \bSig_{\rm R}^{*} = \bfQ\bSig_{\rm R}, \quad \bfP \F^{\top} = \F\bfP^{\top}, \quad \bSig_{\rm R}\F^{\top}=\F\bSig_{\rm R}^{\top} \\
			\pi^* &=\ \pi,\quad \bfxi^* =\ \bfxi,\quad \omega^*=\ \omega,\quad \boldsymbol{\varsigma}^* =\ \boldsymbol{\varsigma}.
\end{align}
\end{subequations}

With these equations, the final form of the power balance becomes:
\begin{empheq}{align}
	\int_{\mathcal{B}} \left( \bfP:\dot{\F} + \pi\dot{\phi} + \bfxi \cdot\nabla \dot{\phi}+\omega\dot d+\boldsymbol{\varsigma}\cdot\nabla\dot d\right)dV_{\rm R} + \int_{\patch_{\rm R}}\bSig_{\rm R}:\dot{\F}\,dA_{\rm R}=  \int_\mathcal{B} \left(\bfb_{\rm R} \cdot \bfv + \alpha \dot{\phi}+\eta\dot d\right)\ dV_{\rm R} + \notag\\
\int_{\partial\mathcal{B}\setminus\patch_{\rm R}} \bft_{\rm R}\cdot\bfv \,dA_{\rm R} + \int_{\partial\mathcal{B}}\big(\zeta \dot{\phi}+\eta_{\partial\mathcal B}\dot d\big)\,dA_{\rm R}+ \int_{\patch_{\rm R}}\bfg_{\rm R}\cdot \bfv\,dA_{\rm R} + \oint_{\partial\patch_{\rm R}}\bff_{\rm R}\cdot\bfv\,dL_{\rm R}.\label{pvp_balance}
\end{empheq}

\paragraph{PVP for droplet.} The same patch $\patch_{\rm R}$ bounds a part $\Cpart$ of the droplet, and the force that the interface exerts on the liquid across $\patch_{\rm R}$ is $-\bfg_{\rm R}$ per unit reference area.
The droplet does not need the kinematic descriptors $\phi$, $\nabla \phi$, $d$, and $\nabla d$ to describe it; thus, the PVP in the droplet follows the standard mechanical form, which yields
\begin{subequations}\label{s2:balDrop}
\begin{align}
\divx\sigL&=\bfzero\quad&&\text{in }\Cpart &&\text{Balance of Lin. Mom.}\label{bolm_drop}\\
J\sigL\F^{-\top}\bfN &=\bfg_{\rm R}&&\text{on }\patch_{\rm R} &&\text{Cauchy's Law}\label{cauchy_drop}
\end{align}
\end{subequations}
where $\sigL = \sigL^{\top}$ is the Cauchy stress in the liquid, $\divx$ is the divergence in the current configuration, $-\bfn$ is the outward unit normal of $\Cpart$ on the patch, with $\bfn\,da=J\F^{-\top}\bfN\dAR$ (Nanson's Relation), and $\F$ and $J$ are evaluated in the matrix at the interface.
The interface force balance \eqref{s2:wallforce} then becomes
\begin{equation}\label{s2:jump}
\big(\bfP-J\sigL\F^{-\top}\big)\,\bfN=\Div_s\bSig_{\rm R}\qquad\text{on } \patch_{\rm R},
\end{equation}
so that the jump in referential traction across the interface is balanced by the surface divergence of the referential surface stress.

\subsection{First and Second Laws of Thermodynamics}

For thermodynamic consistency, the theory must satisfy the \textit{First} and \textit{Second Laws of Thermodynamics}.
In this section we apply these laws to the matrix--interface subregion and to the $i^{\text{th}}$ droplet.

\paragraph{Matrix and Interface.}
Application of the First Law of Thermodynamics, using the internal power representation in \eqref{pvp_balance}, to any subregion $\mathcal{B}$ of the matrix whose boundary may include a patch $\patch_{\rm R}$ of a droplet interface, gives the energy balance
\begin{multline}\label{first_law_integral}
	\frac{d}{dt}\left[\int_{\mathcal{B}} e\dVR + \int_{\patch_{\rm R}} e_\Gamma \dAR\right] = \int_{\mathcal{B}}\big(\bfP:\dot{\bfF} + \pi\dot{\phi} + \bfxi\cdot\nabla\dot{\phi}+\omega\dot d+\boldsymbol{\varsigma}\cdot\nabla\dot d\big)\dVR + \int_{\patch_{\rm R}}\bSig_{\rm R}:\dot{\bfF}\dAR\\ - \int_{\partial\mathcal{B}\setminus\patch_{\rm R}}\bar{e}\,\bfj\cdot\bfN\dAR - \int_{\patch_{\rm R}}\bar{e}_d\,\bfj\cdot\bfN\dAR,
\end{multline}
where $e$ is the internal energy of the matrix per unit reference volume, $e_\Gamma$ is the internal energy of the interface per unit reference area, and $\bar{e}$ and $\bar{e}_d$ are the internal energies per unit volume carried by the liquid flux into $\mathcal{B}$ across $\partial\mathcal{B}\setminus\patch_{\rm R}$ and across $\patch_{\rm R}$, respectively.

Similarly, the Second Law of Thermodynamics in the Clausius--Duhem form states that
\begin{equation}\label{second_law_integral}
	\frac{d}{dt}\left[\int_{\mathcal{B}} s\dVR + \int_{\patch_{\rm R}} s_\Gamma\dAR\right] \geq -\int_{\partial\mathcal{B}\setminus\patch_{\rm R}}\bar{s}\,\bfj\cdot\bfN\dAR - \int_{\patch_{\rm R}}\bar{s}_d\,\bfj\cdot\bfN\dAR,
\end{equation}
where $s$ is the matrix entropy per unit reference volume, $s_\Gamma$ is the interfacial entropy per unit reference area, and $\bar{s}$ and $\bar{s}_d$ are the entropies per unit liquid volume carried by the liquid in the matrix and across the interface, respectively.

\textbf{For a bulk subregion that does not intersect any interface} ($\patch_{\rm R} = \varnothing$), localizing \eqref{first_law_integral} and \eqref{second_law_integral} yields
\begin{equation}\label{first_second_bulk}
	\dot{e} = \bfP:\dot{\bfF} + \pi\dot{\phi} + \bfxi\cdot\nabla\dot{\phi}+\omega\dot d+\boldsymbol{\varsigma}\cdot\nabla\dot d - \Div(\bar{e}\bfj), \qquad \dot{s} \geq -\Div(\bar{s}\bfj) \qquad \text{in }\Omega_m.
\end{equation}
Introducing the bulk Helmholtz free energy $\psi \coloneqq e - Ts$, where $T$ is the absolute temperature, and identifying the liquid chemical potential in the matrix as $\mu \coloneqq \bar{e} - T\bar{s}$, \eqref{first_second_bulk} and \eqref{mass_local} yield the bulk dissipation inequality:
\begin{equation}\label{disspiation_inequality}
	\mathcal{D} \equiv \bfP:\dot{\bfF} + \left(\pi + \frac{\mu}{(1-\phi)^2}\right)\dot{\phi} + \bfxi\cdot\nabla\dot{\phi}+\omega\dot d+\boldsymbol{\varsigma}\cdot\nabla\dot d - \nabla\mu\cdot\bfj - \dot{\psi} \geq 0 \qquad \text{in }\Omega_m.
\end{equation}

\textbf{For a subregion intersecting the interface}, letting $\mathcal{B}$ shrink onto $\patch_{\rm R}$ (so that volume integrals vanish and $\partial\mathcal{B}\setminus\patch_{\rm R}$ approaches $\patch_{\rm R}$ with outward normal $-\bfN$) reduces \eqref{first_law_integral} and \eqref{second_law_integral} to balances on the patch alone.
Since $\patch_{\rm R}$ is arbitrary and fixed in the reference configuration, these localize to
\begin{equation}
	\dot{e}_\Gamma = \bSig_{\rm R}:\dot{\bfF} + \big(\bar{e} - \bar{e}_d\big)\bfj\cdot\bfN, \qquad
	\dot{s}_\Gamma \geq \big(\bar{s} - \bar{s}_d\big)\bfj\cdot\bfN \qquad \text{on }\Swall,\label{thermo_interface}
\end{equation}
where $\bar{e}$ and $\bar{s}$ are evaluated in the matrix at the interface.
Introducing the interfacial Helmholtz free energy per unit reference area $\psi_\Gamma \coloneqq e_\Gamma - Ts_\Gamma$ and the chemical potential of the liquid in the droplet $\mu_d \coloneqq \bar{e}_d - T\bar{s}_d$ gives the interfacial dissipation inequality:
\begin{equation}\label{disspiation_inequality_interface}
	\mathcal{D}_\Gamma \equiv \bSig_{\rm R}:\dot{\bfF} + \big(\mu - \mu_d\big)\bfj\cdot\bfN - \dot{\psi}_\Gamma \geq 0 \qquad \text{on }\Swall.
\end{equation}

\paragraph{Droplet.}
The $i^{\text{th}}$ droplet is bounded by its interface $\Swall$, across which it receives the mechanical work from the traction $-\bfg_{\rm R}$ on the interface velocity $\bfv$ and the influx of liquid at rate $\bfj\cdot\bfN$ carrying internal energy $\bar{e}_d$ and entropy $\bar{s}_d$ per unit volume. Denoting the total internal energy, entropy, and Helmholtz free energy of the $i^{\text{th}}$ droplet by $E_i$, $S_i$, and $\Psi_i \coloneqq E_i - TS_i$, the First and Second Laws for the droplet read
\begin{equation}\label{droplet_1st_2nd}
	\dot{E}_i = -\oint_{\Swall}\bfg_{\rm R}\cdot\bfv\dAR + \oint_{\Swall}\bar{e}_d\,\bfj\cdot\bfN\dAR, \qquad \dot{S}_i \geq \oint_{\Swall}\bar{s}_d\,\bfj\cdot\bfN\dAR.
\end{equation}
Subtracting $T\dot{S}_i$ from $\dot{E}_i$ and recalling $\mu_d = \bar{e}_d - T\bar{s}_d$ yields the following dissipation inequality for the $i^{\text{th}}$ droplet:
\begin{equation}\label{imbalance_droplet}
	\mathcal{D}_i \equiv -\dot{\Psi}_i - \oint_{\Swall}\bfg_{\rm R}\cdot\bfv\dAR + \oint_{\Swall}\mu_d\,\bfj\cdot\bfN\dAR \geq 0.
\end{equation}

\paragraph{Remark 2.5.1.} We consider the incoming flux to bring in both internal energy and entropy, thus contributing to both laws of thermodynamics.
Previous studies in the literature are largely split into two approaches: counting the flux's contribution to the first law only or counting it towards the second law only.
Our approach keeps the possibility open for flux to bring in both internal energy and entropy, and has the advantage that chemical potential emerges naturally from this formulation.
This approach is also considered in \citet{anand2025}.
Furthermore, considering the dissipation at the interface gives a rational way to choose the interface transport law, as was done for evaporation--condensation by \citet{fried2004unified}; we do so in the next section.

\subsection{Constitutive Relations}\label{s2:constitutive}

We now apply the Coleman--Noll procedure~\citep{coleman1963thermodynamics} to the dissipation inequalities \eqref{disspiation_inequality}, \eqref{disspiation_inequality_interface}, and \eqref{imbalance_droplet} to obtain the constitutive relations for the matrix, the interface, and the droplet.

\paragraph{1. Matrix and Interface.}
We assume a general bulk Helmholtz free energy $\psi = \psi(\bfC^{\rm e}, \phi, \nabla\phi, d, \nabla d)$, where $\bfC^{\rm e}= \bfF^{{\rm e}\top}\bfF^{\rm e}$.
Using \eqref{kroner-lee}, the stress-power term $\bfP:\dot{\bfF}$ can be expressed as having contributions from \textit{both} $\dot{\bfF}^{\rm e}$ and $\dot{\phi}$,
\begin{equation}\label{stress_power_split}
	\bfP:\dot{\bfF} = \bfP^{\rm e}:\,\dot{\bfF}^{\rm e} - \bar{p}\,\dot{m}, \qquad \bfP^{\rm e} \coloneqq (1+m)^{1/3}\,\bfP, \qquad \bar{p} \coloneqq - \frac{1}{3(1+m)}\bfP^{\rm e}:\,\bfF^{\rm e}.
\end{equation}
 The term $\bfP^{\rm e}:\,\dot{\bfF}^{\rm e}$ is the power expended on the elastic distortion of the matrix, and $- \bar{p}\,\dot{m}$ is the power expended by the mean pressure $\bar{p}$ on its swelling.
Recalling from \S\ref{mass_conservation} that $\dot{m} = \dot{\phi}/(1-\phi)^2$, and applying the chain rule to $\dot{\psi}$, the inequality \eqref{disspiation_inequality} becomes\footnote{The incompressibility of the matrix, $J^{\rm e} = 1$, will be enforced by a Lagrange-multiplier term that augments $\psi$; the term containing the rate of the multiplier vanishes because $J^{\rm e} = 1$.}
\begin{multline}\label{disspiation_inequality2}
	\mathcal{D} \equiv \left(\bfP^{\rm e} - \pards{\psi}{\bfF^{\rm e}}\right):\dot{\bfF}^{\rm e} + \left(\pi + \frac{\mu - \bar{p}}{(1-\phi)^2} - \pards{\psi}{\phi}\right)\dot{\phi} + \left(\bfxi - \pards{\psi}{\nabla\phi}\right)\cdot\nabla\dot{\phi}\\
	+\left(\omega-\pards{\psi}{d}\right)\dot d+\left(\boldsymbol{\varsigma}-\pards{\psi}{\nabla d}\right)\cdot\nabla\dot d - \nabla\mu\cdot\bfj \geq 0.
\end{multline}

For the interface, we assume a free energy of the form $\psi_\Gamma = \psi_\Gamma(\bfF)$.
The interfacial dissipation inequality \eqref{disspiation_inequality_interface} becomes
\begin{equation}\label{disspiation_inequality_interface2}
	\mathcal{D}_\Gamma \equiv \left(\bSig_{\rm R}-\pards{\psi_\Gamma}{\bfF}\right):\dot{\bfF}+ \big(\mu - \mu_d\big)\bfj\cdot\bfN \geq 0 \qquad \text{on }\Swall.
\end{equation}

Applying the Coleman--Noll procedure to \eqref{disspiation_inequality2} and \eqref{disspiation_inequality_interface2} yields the constitutive relations for the matrix and interface:
\begin{subequations}\label{constitutive_eqns}
\begin{align}
	\bfP^{\rm e} &= \pards{\psi}{\bfF^{\rm e}} && \text{(Elastic Stress)},\label{constitutive_eqns-1}\\
	\pi + \frac{\mu - \bar{p}}{(1-\phi)^2} &= \pards{\psi}{\phi} && \text{(Scalar Microstress)},\label{constitutive_eqns-4}\\
	\bfxi &= \pards{\psi}{\nabla\phi} && \text{(Vector Microstress)},\label{constitutive_eqns-5}\\
	\bfj &= -\mathbf{M}\nabla\mu && \text{(Liquid Flux)},\label{constitutive_eqns-6}\\
	\bSig_{\rm R} &= \pards{\psi_\Gamma}{\bfF} && \text{(Surface Stress)},\label{constitutive_eqns-7}\\
	\bfj\cdot\bfN &= L\big(\mu - \mu_d\big) && \text{(Interface Flux)},\label{constitutive_eqns-8}\\
	\omega &= \pards{\psi}{d}+\omega_{\rm dis},\quad \omega_{\rm dis}\,\dot d\ge0 && \text{(Damage Microforce)},\label{constitutive_eqns-9}\\
	\boldsymbol{\varsigma} &= \pards{\psi}{\nabla d} && \text{(Damage Microstress)},\label{constitutive_eqns-10}
\end{align}
\end{subequations}
where $\mathbf{M}$, a symmetric positive-definite tensor, is the liquid mobility in the matrix, and $L\ge0$ is the permeability of the interface.
The damage microforce is split into an energetic part $\partial\psi/\partial d$ and a dissipative part $\omega_{\rm dis}$ \citep{fremond1996damage,gurtin1996generalized}, whereas the damage microstress $\boldsymbol{\varsigma}$, like $\bfxi$, is taken to be purely energetic.
\paragraph{A Simplifying Constitutive Assumption.} Henceforth, we will assume that there are no external volumetric fields that expend power on $\dot{d}$ and $\dot{\phi}$, thus nullifying $\eta$ and $\alpha$.
The microforce balance \eqref{s2:damagebalance} then gives $\omega=\Div\boldsymbol{\varsigma}$, and therefore, with \eqref{constitutive_eqns-9} and \eqref{constitutive_eqns-10},
\begin{equation}\label{damage_driving_force}
\omega_{\rm dis}=-\left(\pards{\psi}{d}-\Div\pards{\psi}{\nabla d}\right)\equiv Y,
\end{equation}
the free energy released per unit reference volume per unit increase of damage.
The contribution of damage to the dissipation \eqref{disspiation_inequality2} is $Y\dot d$.
Damage is irreversible, $\dot d\ge0$, so the second law holds for any damage evolution law provided that $Y\ge0$ wherever the damage grows; in a local damage theory, this is a restriction on $\psi$.

\paragraph{Remark 2.6.1.} The combination of microforce balance, first and second laws, and Coleman--Noll procedure naturally yields an expression for the chemical potential from the free energy density function.
For $\alpha = 0$, the chemical potential $\mu$ of the liquid in the matrix is:
\begin{equation}\label{mu_bulk_def}
	\mu = \bar{p} + (1-\phi)^2\left(\pards{\psi}{\phi} - \Div\pards{\psi}{\nabla\phi}\right).
\end{equation}
\paragraph{Remark 2.6.2.} Recalling from \eqref{s2:Sigman} that $\bSig_{\rm R}\bfN =\bfzero$ and the constitutive law above that $\bSig_{\rm R} = \pards{\psi_\Gamma}{\bfF}$, we have that $\pards{\psi_\Gamma}{\bfF}\bfN=\bfzero$ everywhere on the surface. Thus, the surface energy density must satisfy this restriction.

\paragraph{2. Droplet.}
To determine the traction $\bfg_{\rm R}$ that the droplet exerts on the interface and the chemical potential $\mu_d$ of the liquid in the droplet, the free energy of the $i^{\text{th}}$ droplet relative to the pure liquid datum (so that the uncompressed pure liquid contributes no free energy) is taken to be
\begin{equation}\label{psi_droplet}
	\Psi_i = -p_i\left(V_i - \bar{V}_i\right),
\end{equation}
where $V_i$ is the volume enclosed by the interface, $\bar{V}_i$ is the volume of liquid in the droplet, and $p_i$ is an unknown scalar, one for each droplet, that serves as a Lagrange multiplier to enforce incompressibility.
Using the kinematic and transport rates \eqref{V_i_dot} and \eqref{droplet_mass}, the time derivative of \eqref{psi_droplet} is
\begin{equation}\label{rate_psi_droplet}
	\dot{\Psi}_i = -\dot{p}_i\left(V_i - \bar{V}_i\right) + p_i\oint_{\Swall}\bfv\cdot J\F^{-\top}\bfN\dAR + p_i\oint_{\Swall}\bfj\cdot\bfN\dAR.
\end{equation}
Substituting \eqref{rate_psi_droplet} into the droplet dissipation inequality \eqref{imbalance_droplet} gives
\begin{equation}\label{dissipation_droplet}
	\mathcal{D}_i \equiv \dot{p}_i\left(V_i - \bar{V}_i\right) - \oint_{\Swall}\left(\bfg_{\rm R} + p_iJ\F^{-\top}\bfN\right)\cdot\bfv\dAR + \oint_{\Swall}\left(\mu_d - p_i\right)\bfj\cdot\bfN\dAR \geq 0.
\end{equation}
We take the droplet to be inviscid, so that $\bfg_{\rm R}$ and $\mu_d$ do not depend on the rates $\dot{p}_i$, $\bfv$, and $\bfj\cdot\bfN$. In the Coleman--Noll procedure, these three rates can be varied independently of one another and each can take either sign, requiring each coefficient in \eqref{dissipation_droplet} to vanish:
\begin{equation}\label{droplet_results}
	V_i = \bar{V}_i, \qquad \bfg_{\rm R} = -p_iJ\F^{-\top}\bfN, \qquad \mu_d = p_i.
\end{equation}
The first relation in \eqref{droplet_results} is the incompressibility of the droplet; it emerges here as the coefficient of $\dot{p}_i$ because no constitutive equation is assigned to $p_i$, and it serves as the constraint equation that determines $p_i$. 
The second, with Cauchy's law for the droplet in \eqref{s2:balDrop}, gives $\sigL\bfn = -p_i\bfn$ on the interface, which identifies the Lagrange multiplier $p_i$ enforcing incompressibility as the pressure that the $i^{\text{th}}$ droplet exerts on its interface, with a single value for each droplet. The third establishes that the chemical potential of the liquid in the droplet equals this pressure. The droplet itself does not dissipate ($\mathcal{D}_i = 0$).

\subsection{Summary of Equations}\label{s2:aug}

In summary, the coupled evolution of the swollen matrix and embedded droplets is governed by the balance laws and kinetic relations
\begin{empheq}[box=\widefbox]{alignat=3}
	\Div\bfP + \bfb_{\rm R} &= \bfzero &&\quad \text{in }\Omega_m &&\quad \text{(Mech. Eqm.)},\label{sum:mech}\\
	\dot{m} + \Div\bfj &= 0, \quad \bfj = -\mathbf{M}\nabla\mu &&\quad \text{in }\Omega_m &&\quad \text{(Liquid Cons. \& Flux)},\label{sum:flux}\\
	\bfP\bfN &= -p_iJ\F^{-\top}\bfN + \Div_s\bSig_{\rm R} &&\quad \text{on }\Swall &&\quad \text{(Interface Force)},\label{sum:interface}\\
	\bfj\cdot\bfN &= L\left(\mu - p_i\right) &&\quad \text{on }\Swall &&\quad \text{(Interface Flux)},\label{sum:interface-flux}\\
	\dot{\bar{V}}_i &= \oint_{\Swall}\bfj\cdot\bfN\dAR, \quad V_i = \bar{V}_i &&\quad i=1,\dots,K &&\quad \text{(Droplet Growth)},\label{sum:droplet}\\
	\dot d &\ge 0,\quad d \text{ from its evolution law} &&\quad \text{in }\Omega_m &&\quad \text{(Damage)},\label{sum:damage}
\end{empheq}
together with the constitutive relations for the elastic stress, the chemical potential of the liquid in the matrix, surface stress, and driving force for damage,
\begin{empheq}[box=\widefbox]{alignat=3}
	\bfP^{\rm e} &= (1+m)^{1/3}\,\bfP = \pards{\psi}{\bfF^{\rm e}} &&\quad \text{in }\Omega_m &&\quad \text{(Elastic Stress)},\label{sum:Pe}\\
	\mu &= \bar{p} + (1-\phi)^2\left(\pards{\psi}{\phi} - \Div\pards{\psi}{\nabla\phi}\right) &&\quad \text{in }\Omega_m &&\quad \text{(Chem. Potential)},\label{sum:mu}\\
	\bSig_{\rm R} &= \pards{\psi_\Gamma}{\bfF} &&\quad \text{on }\Swall &&\quad \text{(Surface Stress)},\label{sum:Sigma}\\
	\omega_{\rm dis} &=-\left(\pards{\psi}{d}-\Div\pards{\psi}{\nabla d}\right) &&\quad \text{in }\Omega_m &&\quad \text{(Damage Driving Force)}, \label{sum:damage-force} 
\end{empheq}
subject to the incompressibility of the matrix, $J^{\rm e} = 1$, with the mean pressure $\bar{p} =- \frac{1}{3(1+m)}\bfP^{\rm e}:\,\bfF^{\rm e}$ and an interfacial free energy that satisfies $(\partial\psi_\Gamma/\partial\bfF)\bfN = \bfzero$.

The free energy of the system is the sum of the free energies of the matrix, the interfaces, and the droplets,
\begin{equation}\label{s2:Psi}
	\Psi = \int_{\Omega_m}\psi\dVR + \sum_{i=1}^K\oint_{\Swall}\psi_\Gamma\dAR + \sum_{i=1}^K\Psi_i ,
\end{equation}
in which the droplet free energies \eqref{psi_droplet} and the Lagrange-multiplier term in $\psi$ vanish whenever the incompressibility constraints hold.
When the body force and the microtractions $\zeta$ and $\eta_{\partial\mathcal B}$ vanish and the outer boundary $\partial\Omega$ is impermeable and either fixed or traction-free, $\Psi$ evolves according to (\ref{app:imbalance})
\begin{equation}\label{s2:imbalance}
	\dot{\Psi} = -\int_{\Omega_m} \nabla\mu\cdot\mathbf{M}\nabla\mu\dVR - \sum_{i=1}^K\oint_{\Swall} L\big(\mu - p_i\big)^2\dAR - \int_{\Omega_m}Y\dot d\dVR \leq 0 .
\end{equation}
The free energy of the system decreases only through diffusion in the matrix, transfer of liquid across the interfaces, and damage of the network.
Under a dead traction $\bft_{\rm R}$, the same result holds for $\Psi-\int_{\partial\Omega}\bft_{\rm R}\cdot\bfchi\dAR$.
$\Psi$ is stationary only when $\mu$ is uniform in $\Omega_m$ and equal to the pressure in every droplet, $\mu = p_1 = \dots = p_K$, and the damage ceases to evolve ($\dot{d}=0$).

\section{Specialization of Framework}
We now specialize the general framework developed in \S2 to specific constitutive choices for the matrix and interface and obtain the resulting system of governing equations.
For the matrix, we decompose the bulk Helmholtz free energy per unit reference volume into an elastic contribution and a mixing contribution:
\begin{equation}\label{free_energy}
\psi \equiv \psi(\bfC^{\rm e}, \phi, d) = \psi_{\rm el}(\bfC^{\rm e}, \phi, d) + \psi_{\rm mix}(\phi).
\end{equation}
Because we have developed a sharp-interface model, we take the free energy to be independent of $\nabla\phi$. 
Thus, the constitutive law \eqref{constitutive_eqns-5} yields $\bfxi = \bfzero$, and in the absence of an external microforce ($\alpha = 0$), the microforce balance \eqref{freezing-evol} gives $\pi = 0$.
Likewise, because the damage model adopted here is local, the free energy is independent of $\nabla d$.
Thus, the constitutive law \eqref{constitutive_eqns-10} yields $\boldsymbol{\varsigma} = \bfzero$, the microscopic traction condition \eqref{s2:damagetraction} requires $\eta_{\partial\mathcal B} = 0$, and the damage driving force \eqref{damage_driving_force} reduces to $Y=-\partial\psi/\partial d$.
Below we specify the elastic, damage, mixing, and interfacial free energies.

\subsection{Network Elasticity: Flory--Rehner Model}\label{s3:FR}
We adopt the Flory--Rehner elastic free energy \citep{flory1943statistical,hong2008theory} for describing the strain energy of the swollen matrix.
The dry, cross-linked polymer network is taken as the reference state.
The energy is degraded by a factor of $(1-d)$, where $d \in [0,1)$ is a damage variable:
\begin{equation}\label{psi_el}
\psi_{\rm el}(\bfC^{\rm e},\phi,d)=(1-d)\,\frac{G}{2}\left(\operatorname{tr}\bfC-3-2\ln J\right)+q\left(J^{\rm e}-1\right),\qquad
\operatorname{tr}\bfC=J^{2/3}\operatorname{tr}\bfC^{\rm e},\quad J=\frac{1}{1-\phi},
\end{equation}
where $\bfC=\bfF^{\top}\bfF$, $G$ is the shear modulus of the dry network and $q$ is a Lagrange multiplier enforcing elastic incompressibility, $J^{\rm e}=1$.
Since $J$ is uniquely determined by $\phi$, $\psi_{\rm el}$ has the constitutive dependence on $(\bfC^{\rm e},\phi,d)$ assumed in \S\ref{s2:constitutive}.

Evaluating the elastic stress from \eqref{constitutive_eqns-1} with $\bfP^{\rm e}=J^{1/3}\bfP$ and $\bfF^{\rm e}=J^{-1/3}\bfF$ gives the first Piola--Kirchhoff stress as
\begin{equation}\label{stress_special}
	\bfP=(1-d)G\bfF+q\bfF^{-\top},	
\end{equation}
and the mean pressure from \eqref{stress_power_split} as
\begin{equation}\label{pbar_special}
	\bar{p} = -\left(\frac{q}{J} + \frac{(1-d)G\operatorname{tr}\bfC}{3J} \right).
\end{equation}

\subsection{Network Damage}\label{s3:damage}
As a droplet grows from a stress-free, elastocapillary-length-sized seed to tens of microns in size, the network chains near the droplet wall undergo stretches well beyond their finite extensibility and break irreversibly.
\citet{kim2020extreme} provided compelling evidence that in such an \textit{extreme}, phase-separation-driven growth of a cavity, there is no localized damage or fracture; instead, this process results only in distributed damage around the cavity.
They argued that the length scale of the cavity growth process remains below the length scale obtained from the balance between fracture toughness and elastic stiffness, and hence, \textit{scale-free growth} is observed in contrast to classical fracture.
To capture this regime of distributed damage, we follow the statistical network framework of \citet{vernerey2018statistical} and model the surviving fraction of load-bearing chains, $1-d$, as a rate-independent function of the maximum stretch history experienced at each material point, measured through the first invariant $\operatorname{tr}\bfC$:
\begin{equation}\label{damage_law}
\mathcal H(\bfX,t)=\max\Big(I_c,\ \max_{s\le t}\operatorname{tr}\bfC(\bfX,s)\Big),\qquad 1-d=\left(\frac{I_c}{\mathcal H}\right)^{\beta}.
\end{equation}
Here, $I_c$ is the threshold invariant for damage initiation and $\beta > 0$ governs the rate of softening with increasing stretch.
We adopt representative values $I_c=5.58$ and $\beta=0.45$ in this work\footnote{%
See \ref{app:sensitivity} for the sensitivity to $I_c$ and $\beta$.}.

The damage driving force is
\begin{equation}\label{Y_special}
Y=-\pards{\psi}{d}=\frac{G}{2}\left(\operatorname{tr}\bfC-3-2\ln J\right) \ge 0.
\end{equation}
Since $\mathcal H$ is non-decreasing in time, $\dot d \ge 0$ everywhere; thus the damage dissipation $Y\dot d$ is guaranteed to be non-negative, and the evolution law \eqref{damage_law} satisfies the second law of thermodynamics identically.

\subsection{Mixing}\label{s3:mix}
We choose the Flory--Huggins mixing free energy \citep{flory1942thermodynamics,huggins1941solutions} in this work.
Considering the liquid and the elastic network as the two species in the mixture, the free energy of mixing per unit current volume of the swollen matrix is $\frac{k_BT}{\nu}\left\{\phi \ln \phi +\chi \phi(1-\phi) \right\}$, where $k_B$ is the Boltzmann constant, $T$ is the temperature, $\nu$ is the volume of a liquid molecule, and $\chi$ is the Flory interaction parameter.
A unit reference volume of the matrix occupies the current volume $J = 1/(1-\phi)$, so that the mixing free energy per unit reference volume is
\begin{equation}\label{psi_mix}
	\psi_{\rm mix}(\phi) = \frac{k_BT}{\nu}\left\{\frac{\phi}{1-\phi} \ln \phi +\chi\, \phi \right\}.
\end{equation}
The mixing free energy, together with \eqref{psi_el}, gives the chemical potential in the matrix as
\begin{equation}\label{mu_special}
	\mu = -\frac{q+(1-d)G}{J} + \frac{k_BT}{\nu}\left\{\ln \phi + (1-\phi) +\chi (1-\phi)^2 \right\}.
\end{equation}
Thus, $\mu$ contains contributions from mixing and elasticity.

\subsection{Interface}\label{s3:int}
The droplet--matrix interface stores a constant surface energy $\gamma$ per unit deformed area,
\begin{equation}\label{psi_int}
	\Psi_{\rm int} = \sum_i\oint_{\Swall}\gamma\, da = \sum_i\oint_{\Swall}\gamma J_\Gamma\dAR ,
\end{equation}
where $J_\Gamma = J\lvert\bfF^{-\top}\bfN\rvert$ is the ratio of the current to the reference area of the interface, so that $\psi_\Gamma = \gamma J_\Gamma$.
The surface stress \eqref{constitutive_eqns-7} is then a uniform tension $\gamma$ in the deformed interface, and its surface divergence is (\ref{app:surf})
\begin{equation}\label{divsurf_special}
	\Div_s\bSig_{\rm R} = \gamma\kappa\,J\bfF^{-\top}\bfN,
\end{equation}
where $\kappa = -\operatorname{div}_s\bfn$ is the total curvature of the deformed interface with unit normal $\bfn$, positive for a convex droplet, and $\operatorname{div}_s$ is the surface divergence on the deformed interface.

\subsection{Summary of Governing Equations for the Specialized Case}\label{s3:governing}

Collecting the specialized constitutive relations from \S\ref{s3:FR}--\S\ref{s3:int} into the general framework of \S\ref{s2:aug} gives a system of governing equations for the bulk fields $\{\bfchi, \phi, q\}$, the local stretch history $\mathcal H$ (which determines $d$), and the droplet variables $\{p_i, \bar{V}_i\}$ ($i=1,\dots,K$):
\begin{empheq}[box=\fbox]{alignat=3}
	&\Div\left[(1-d)\,G\,\bfF + q\,\bfF^{-\top}\right] + \bfb_{\rm R} = \bfzero &&\quad \text{in }\Omega_m &&\quad \text{(Mech. Eqm.)},\label{sp:mech}\\
	&J \equiv \det\bfF = \frac{1}{1-\phi} &&\quad \text{in }\Omega_m &&\quad \text{(Swelling)},\label{sp:swell}\\
	&\left[(1-d)\,G\,\bfF + q\,\bfF^{-\top}\right]\bfN + J p_i\bfF^{-\top}\bfN = J\gamma\kappa\,\bfF^{-\top}\bfN &&\quad \text{on }\Swall &&\quad \text{(Interface Force)},\label{sp:traction}\\
	&\frac{\dot{\phi}}{(1-\phi)^2} = \Div\left(\mathbf{M}\nabla\mu\right), \quad \mathbf{M} = M_0\,J\,\bfC^{-1} &&\quad \text{in }\Omega_m &&\quad \text{(Liquid Cons.)},\label{sp:flux}\\
	&\mu = -\frac{q+(1-d)G}{J} + \frac{k_BT}{\nu}\big\{\ln \phi + (1-\phi) + \chi (1-\phi)^2\big\} &&\quad \text{in }\Omega_m &&\quad \text{(Chem. Potential)},\label{sp:mu}\\
	&-\mathbf{M}\nabla\mu\cdot\bfN = L\left(\mu - p_i\right) &&\quad \text{on }\Swall &&\quad \text{(Interface Flux)},\label{sp:perm}\\
	&\dot{\bar{V}}_i = -\oint_{\Swall}\mathbf{M}\nabla\mu\cdot\bfN\dAR &&\quad i=1,\dots,K &&\quad \text{(Droplet Growth)},\label{sp:droplet}\\
	&\bar{V}_i = V_i = -\frac{1}{3}\oint_{\Swall}\bfchi\cdot J\bfF^{-\top}\bfN\dAR &&\quad i=1,\dots,K &&\quad \text{(Droplet Volume)},\label{sp:vol}\\
	&1-d = \left(\frac{I_c}{\mathcal H}\right)^{\!\beta} &&\quad \text{in }\Omega_m &&\quad \text{(Damage Law)},\label{sp:damage}\\
	&\mathcal H(\bfX,t) = \max\Big(I_c,\ \max_{s\le t}\operatorname{tr}\bfC(\bfX,s)\Big) &&\quad \text{in }\Omega_m &&\quad \text{(Stretch History)}.\label{sp:history}
\end{empheq}
Here, $M_0$ is the isotropic spatial mobility of the liquid (so that the spatial flux is $-M_0\operatorname{grad}\mu$).
The system is completed by appropriate mechanical and flux boundary conditions on the external boundary $\partial\Omega$, together with initial conditions for $\phi$, $\mathcal H$, and $\bar{V}_i$.

\section{Saturation Equilibrium of the Matrix}\label{s4:saturation}
Experiments on silicone and fluorinated oil by \citet{style2018liquid} showed that the saturation concentration of the matrix increased linearly with temperature in the range they considered; this reported dependence, when converted to volume fraction, becomes: $\phi_{sat}(T) = 4.69 \times 10^{-4}\ T + 0.01722$, with $T$ in $^{\circ}$C.
For a freely swollen, homogeneous matrix in equilibrium with a bath of pure liquid at $\mu = 0$ (taken as the datum), we obtain from \eqref{stress_special} and \eqref{mu_special} 
\begin{equation}\label{phi_sat_full}
	\frac{G\nu}{k_BT}\Big[(1-\phi_{sat})^{1/3} - (1-\phi_{sat})\Big] + \ln \phi_{sat} + (1-\phi_{sat}) + \chi (1-\phi_{sat})^2 = 0,
\end{equation}
where we have used $J = (1-\phi_{sat})^{-1}$, $\bfP = \bfzero$, $\bfF = J^{1/3}\id$, $d=0$, and $q = -G J^{2/3}$.
For the silicone gels considered in this work (see Table~\ref{tab:matprops}), the elastic prefactor $G\nu/(k_BT)$ is small ($\le 0.026$), and the first term shifts the root $\phi_{sat}$ by less than $0.1\%$ of its value for all values of $\chi$ used in this work.
Therefore, we adopt the simpler Flory--Huggins relation,
\begin{equation}\label{phi_sat}
	\ln \phi_{sat} + (1-\phi_{sat}) +\chi (1-\phi_{sat})^2 = 0.
\end{equation}
The negligible effect of matrix stiffness on the saturation volume fraction is consistent with the experimental reporting of \citet{style2018liquid}.
The interaction parameter $\chi(T) = -[\ln\phi_{sat} + (1-\phi_{sat})]/(1-\phi_{sat})^2$ can be obtained from solubility measurements.
In this study, we consider saturation at $T=44\,^\circ$C and a quench to room temperature, $T=23\,^\circ$C.

\section{Numerical Implementation}\label{benchmarking}
We solve the coupled system \eqref{sp:mech}--\eqref{sp:history} using the open-source finite-element package \texttt{FEniCSx} \citep{BarattaEtal2023, ScroggsEtal2022, BasixJoss, AlnaesEtal2014, stewart2025, anand2025}.
We study three geometries: (i) a single, spherical droplet growing inside a spherically symmetric cell (\S\ref{s6:unloaded}), (ii) a single droplet growing inside an axisymmetric spherical cell under uniaxial load (\S\ref{s6:loaded}), and (iii) eight droplets in an axisymmetric composite-stiffness matrix with and without uniaxial load (\S\ref{s6:ripening}).
Lengths are in $\mu$m and times in units of $\mu\mathrm{m}^2/D$, where $D$ is the diffusivity of the liquid in the matrix.
The scalar mobility is $M_0 = D\,\phi_{sat}J_0^{-1/3}/(k_BT/\nu)$, so that the referential mobility of the uniformly swollen matrix, $M_0J_0^{1/3}$, equals $D\,\phi_{sat}/(k_BT/\nu)$.
We choose a sufficiently large interfacial permeability, $L=100D/(G\,\mu\mathrm m)$, with $G$ the shear modulus of the matrix around the droplet, to promote rapid interfacial exchange, such that droplet growth is predominantly controlled by diffusion through the surrounding matrix.
All three solvers use backward-Euler time integration and update $\mathcal H$ at the end of each converged step, and each droplet carries its pressure $p_i$ and liquid volume $\bar V_i$ as global scalar unknowns.
The weak form and its discretization are given in \ref{app:weak}.

\paragraph{Unloaded single droplet.}
The reference configuration is discretized using a one-dimensional, radially graded mesh comprising 4000 elements; doubling this number changes the equilibrium radius and pressure by less than one part in $10^{7}$.
The radial displacement $u$ is interpolated with quadratic Lagrange elements, and $\mu$, $\phi$ and the mechanical part of the chemical potential, $\varpi=-(q+(1-d)G)/J$, with linear ones; $q$ is evaluated from $\varpi$ at the quadrature points, where $\mathcal H$ is also stored.
The system is solved monolithically by Newton's method with a direct linear solver in \texttt{DOLFINx} \citep{BarattaEtal2023}.
\begin{figure}[H]
\centering
\includegraphics{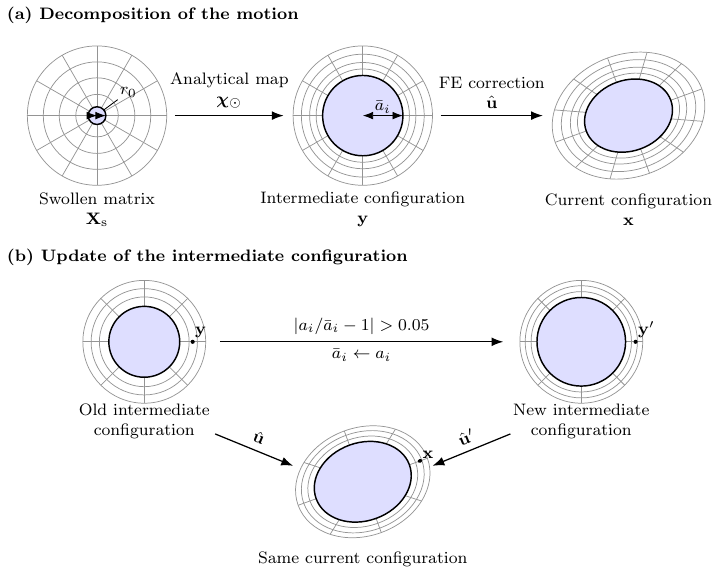}
\caption{Analytical mapping and finite-element correction for an axisymmetric droplet (schematic, not to scale; grid lines illustrate the configurations rather than the actual finite-element mesh). (a) The radial map carries a nucleus of radius $r_0$ in the swollen matrix to a sphere of radius $\bar a_i$ in the intermediate configuration; the finite-element displacement determines the current shape. The map is blended to the identity away from the droplet (\ref{app:numerics}, where the symbols are defined). (b) The map is updated when the equivalent current radius $a_i$ differs from $\bar a_i$ by more than $5\%$. The positions of material points in the current configuration are preserved by transferring the displacement and the material fields to the new intermediate configuration, up to discretization and interpolation errors.}\label{fig:analytical_map}
\end{figure}
\paragraph{Axisymmetric problems.}
As a droplet grows from its stress-free seed, the circumferential stretch at the droplet--matrix wall can reach several hundred, which can be computationally challenging for any fixed reference mesh.
To tackle this computational issue, we decompose the total deformation gradient as 
\begin{equation}
	\bfF=J_0^{1/3}\hat\bfF\bfF_{\odot},
\end{equation}
where $J_0^{1/3}$ represents the initial free swelling, $\bfF_{\odot}$ is an analytical spherical deformation map, and $\hat{\bfF}$ captures the remaining deformation and distortion from the intermediate spherical deformation, as shown in Fig.~\ref{fig:analytical_map}.

We introduce an intermediate spherical state: an isochoric expansion from a seed of radius $r_0$ to an intermediate sphere of radius $\bar a_i$ via $r^3 = R^3 + \bar a_i^{\,3} - r_0^3$, where $R$ and $r$ denote the radial coordinates in the uniformly swollen matrix and in the intermediate configuration, respectively. 
This allows us to accommodate large changes in droplet size without requiring the finite-element displacement to represent the entire expansion from the nucleus.
We define the finite-element mesh in the intermediate spherical configuration.
The stresses and damage history are evaluated using the full deformation gradient, and the transport equations are transformed consistently to the mapped configuration.
The mesh consists of six-node triangles with Taylor--Hood-type interpolation (quadratic for the displacement and linear for the other fields), and is graded toward each droplet wall (\ref{app:numerics}). The loaded cell has $2726$ elements and the composite-stiffness matrix $56{,}849$. Refining the loaded cell to $10{,}829$ elements (nominal stretch $\lambda=1.2$, \S\ref{s6:loaded}) changes the final radius, pressure, and aspect ratio by less than $0.04\%$, and halving the time step in the composite-stiffness matrix ($\lambda=1$ and $1.1$) changes the closure times by less than $0.02\%$.

The use of an intermediate computational configuration is consistent with arbitrary Lagrangian--Eulerian (ALE) formulations for hyperelastic solids \citep{kuhl2004ale}.
We further require that the map radius $\bar a_i$ is reset to the volume-equivalent current radius $a_i=(3V_i/4\pi)^{1/3}$ whenever $|a_i/\bar a_i-1|>0.05$ (Fig.~\ref{fig:analytical_map}b).
This limits the mismatch between the intermediate and current volume-equivalent radii, without constraining the nonspherical deformation.
At each update the mesh is repositioned without changing its connectivity, and the fields are transferred at corresponding material points. 
The construction of the map, the transformed equations, and the update are given in \ref{app:numerics}.
\myspace
\section{Representative Cases}\label{s6:cases}
We now apply the specialized model to three representative configurations motivated by the experiments of \citet{style2018liquid}, \citet{kim2020extreme}, and \citet{rosowski2020elastic}, and compare our findings with these experiments, qualitatively and quantitatively, whenever possible.
The material parameters used in these studies are consolidated in Table~\ref{tab:matprops}.
\myspace 
\begin{table}[h]
\centering\footnotesize
\caption{Material properties of the silicone gel--fluorinated oil system. The temperature is $T = 23\,^\circ$C after the quench.}\label{tab:matprops}
\begin{tabular}{@{}llll@{}}\toprule
Property & Symbol & Value & Source\\\midrule
\multicolumn{4}{@{}l}{\textit{Gel}}\\
Young's modulus (dry gel) & $E$ & $4.2$, $20.5$, $186$, $675$, $837$~kPa & \citet{style2018liquid}\\
Shear modulus (dry network) & $G$ & $E/3$ & incompressible\\
Damage threshold & $I_c$ & $5.58$ & chosen (\S\ref{s3:damage})\\
Damage exponent & $\beta$ & $0.45$ & chosen (\S\ref{s3:damage})\\\addlinespace
\multicolumn{4}{@{}l}{\textit{Liquid and mixing}}\\
Thermal energy & $k_BT$ & $4.09\times10^{-21}$~J & $T = 23\,^\circ$C\\
Volume of a liquid molecule & $\nu$ & $0.37$~nm$^3$ & molar density $4494$~mol\,m$^{-3}$ \citep{style2018liquid}\\
Mixing energy density & $k_BT/\nu$ & $11$~MPa & \citet{style2018liquid}\\
Saturation at $44\,^\circ$C (initial state) & $\phi_0$ & $0.03786$ & solubility fit of \citet{style2018liquid}\\
Saturation at $23\,^\circ$C & $\phi_{sat}$ & $0.02801$ & solubility fit of \citet{style2018liquid}\\
Interaction parameter at $23\,^\circ$C & $\chi$ & $2.7554$ & Eq.~\eqref{phi_sat}\\\addlinespace
\multicolumn{4}{@{}l}{\textit{Interface and transport}}\\
Surface energy & $\gamma$ & $4$~mN\,m$^{-1}$ & \citet{rosowski2020elastic}\\
Liquid diffusivity in the matrix& $D$ & $\approx 5\times10^{-11}$~m$^2$\,s$^{-1}$ & \citet{rosowski2020elastic}\\
Interfacial permeability & $L$ & $100\,D/(G\,\mu\mathrm{m})$ & chosen; fast exchange\\\bottomrule
\end{tabular}
\vspace{3pt}
\end{table}

\myspace
\subsection{Case I: Droplet Growth in a Homogeneous Matrix}\label{s6:unloaded}
We first consider phase separation in a homogeneous, unloaded matrix at low-to-moderate liquid volume fraction, where inter-droplet separations are large enough to ignore mechanical interactions \citep{saeedi2025elastic, saeedi2025push, saeedi2026effect} and each droplet can be idealized as growing at the center of an isolated representative spherical cell.

\subsubsection{Problem Setup}
\paragraph{Geometry.}
We consider a single spherical droplet sitting at the center of a spherical matrix cell of outer radius $R_b$ in the swollen matrix.
The external boundary of the matrix cell is taken to be impermeable and traction-free.
Each droplet grows from a stress-free spherical nucleus of elastocapillary radius $r_0 = \gamma/(E/3)$.
The cell radius is determined from the volume per droplet, $\tfrac{4}{3}\pi R_b^3 = 1/n_d$, using the empirical linear scaling of droplet number density with Young's modulus measured by \citet{style2018liquid}: $n_d = 1.6\times 10^{-6}\,\mu\mathrm{m}^{-3} + 1.49\times 10^{-11}\,\mu\mathrm{m}^{-3}\,\mathrm{Pa}^{-1}\,E$.
The inputs $r_0$ and $R_b$ are summarized alongside the equilibrium results in Table~\ref{tab:unloaded}.
Growth proceeds until equilibrium is reached, with $\mu$ uniform throughout the matrix and equal to the droplet pressure $p_d$ (written for $p_i$ when the droplet index is not needed).

\subsubsection{Results}
\begin{figure}[h]
\centering\includegraphics[width=\textwidth]{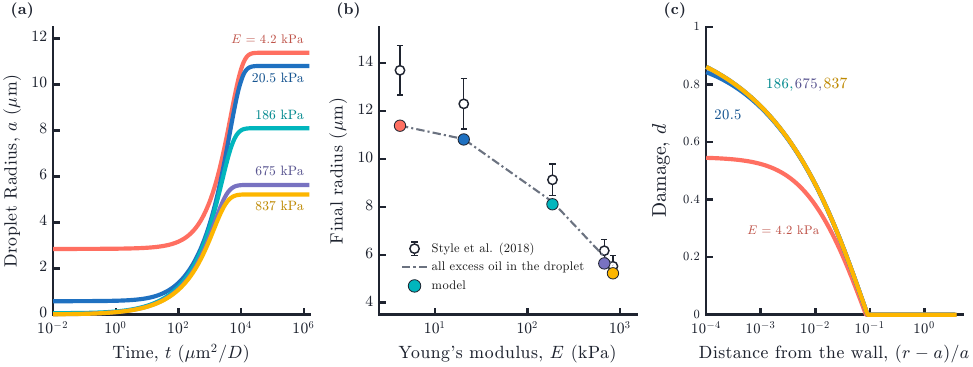}
\caption{Single droplet in a homogeneous matrix. (a) Droplet radius versus scaled time. (b) Equilibrium radius versus matrix Young's modulus: model predictions (filled), experimental measurements of \citet{style2018liquid} (open, mean $\pm$ standard deviation), and the mass-balance bound $a_{\rm mb}$ (dash-dot). (c) Spatial distribution of network damage around the equilibrated droplet versus normalized distance from the wall.}\label{fig:unloaded}
\end{figure}

Figure~\ref{fig:unloaded} shows the collected results for a single droplet growing inside a homogeneous matrix.
For all five samples, the droplet radius increases monotonically with time until it settles at its equilibrium value (Fig.~\ref{fig:unloaded}a).
The stiffer matrices equilibrate faster because of their smaller final size and smaller diffusion length $R_b$.
The equilibrium size has an inverse relationship with stiffness, as seen in Fig.~\ref{fig:unloaded}b, with the equilibrium radius decreasing from $11.39\,\mu$m at $E = 4.2$~kPa to $5.23\,\mu$m at $E = 837$~kPa.
The predicted droplet sizes closely track the sizes measured by \citet{style2018liquid} and lie 5--17\% below the reported experimental means.
\begin{table}[h]
\centering\footnotesize
\caption{Single droplet in a homogeneous matrix: initial nucleus radius $r_0$, cell radius $R_b$, computed final radius $a$, mass-balance upper bound $a_{\rm mb}$ (holding all liquid initially above $\phi_{sat}$), experimental radius measured by \citet{style2018liquid} (mean $\pm$ standard deviation), equilibrium droplet pressure $p_d$, and final wall damage $d_w$.}\label{tab:unloaded}
\begin{tabular}{@{}lccccccc@{}}\toprule
$E$ (kPa) & $r_0$ ($\mu$m) & $R_b$ ($\mu$m) & $a$ ($\mu$m) & $a_{\rm mb}$ ($\mu$m) & measured ($\mu$m) & $p_d$ (kPa) & $d_w$\\\midrule
4.2 & 2.857 & 52.37 & 11.39 & 11.39 & $13.7\pm1.0$ & 3.17 & 0.55\\
20.5 & 0.585 & 50.04 & 10.81 & 10.83 & $12.3\pm1.1$ & 13.55 & 0.89\\
186 & 0.065 & 37.94 & 8.11 & 8.21 & $9.13\pm0.65$ & 117.7 & 0.98\\
675 & 0.018 & 27.36 & 5.64 & 5.92 & $6.17\pm0.47$ & 424.9 & 0.99\\
837 & 0.014 & 25.70 & 5.23 & 5.56 & $5.52\pm0.46$ & 526.7 & 0.99\\\bottomrule
\end{tabular}
\end{table}

A relevant baseline for comparison is the size of the droplet \textit{if} all of the supersaturated liquid is taken up by the droplet (shown in Fig.~\ref{fig:unloaded}b by the dash-dot line).
For soft samples ($E = 4.2$ and $20.5$~kPa), this baseline matches the prediction of our model, whereas for the stiffer samples ($E = 186$, $675$, and $837$~kPa), the model prediction lies slightly below the dash-dot line.
There are two physical mechanisms that govern this behavior.
First, because the nucleation density $n_d$ increases with $E$, the representative cell radius $R_b$ shrinks with stiffness, reducing the total supersaturated liquid available per droplet.
In the two soft samples, this mass-balance effect dominates completely: the droplet absorbs essentially all liquid above $\phi_{sat}$, with $a$ matching the mass-balance limit $a_{\rm mb}$ to within $0.2\%$.
Second, in the stiffer samples ($E \ge 186$~kPa), the equilibrium droplet pressure rises to $1$--$5\%$ of $k_BT/\nu$; because the surrounding matrix equilibrates at an elevated chemical potential $\mu = p_d > 0$, it retains a higher dissolved liquid fraction, causing the droplet to arrest $1\%$ ($186$~kPa) to $6\%$ ($837$~kPa) below $a_{\rm mb}$.
Notably, since $a_{\rm mb}$ itself lies below the experimental mean in the softest samples, the modest underprediction there stems from the assumed liquid budget ($n_d$, $\phi_0$, and $\phi_{sat}$) rather than from the elastic or damage constitutive laws.

At equilibrium, the hoop stretch at the droplet wall measured from the dry network, $a\,J_0^{1/3}/r_0$, increases with stiffness, from $4$ at $4.2$~kPa to $369$ at $837$~kPa, and the wall damage $d_w$ from $0.55$ to $0.99$ (Table~\ref{tab:unloaded}).
The damage is nonetheless confined to a thin shell around the droplet: it vanishes beyond $(r-a)/a=0.09$, where $r$ is the current distance from the droplet center, in the four stiffer samples, and slightly closer to the wall, at $0.085$, in the softest (Fig.~\ref{fig:unloaded}c).
This thickness is set by the kinematics and the threshold alone. Around a droplet grown far beyond its nucleus ($a\gg r_0$), the hoop stretch from the stress-free matrix at current radius $r$ is $\lambda_\theta=(1-a^3/r^3)^{-1/3}$. Damage starts where $J_0^{2/3}(2\lambda_\theta^2+\lambda_\theta^{-4})=I_c$, which gives $\lambda_\theta=1.63$ and $r=1.09\,a$.

\subsection{Case II: Droplet Growth and Cycling in a Loaded Matrix}\label{s6:loaded}
Motivated by the experiments of \citet{kim2020extreme} on droplets grown and thermally cycled in uniaxially stretched samples, we next examine how applied uniaxial loads affect the droplet shape and its shrinkage and regrowth process.

\subsubsection{Problem Setup}
\begin{figure}[h]
\centering
\includegraphics[width=0.5\textwidth]{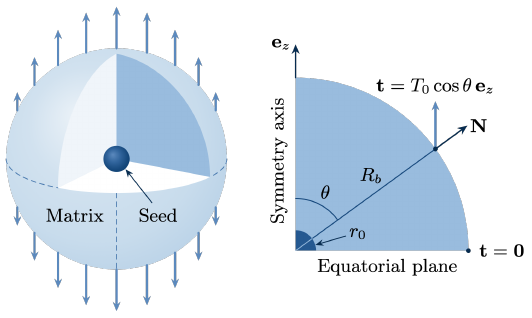}
\caption{Axisymmetric loaded cell of Case~II shown under uniaxial tension. By axial and equatorial symmetry, only the shaded quarter of the meridian plane is discretized. The dead traction on the outer boundary is $\mathbf t=T_0\cos\theta\,\mathbf e_z$, with $T_0=(E/3)J_0^{-1/3}(\lambda-\lambda^{-2})$ and $\theta$ the polar angle from the loading axis.}\label{fig:cell}
\end{figure}

\paragraph{Geometry and loading.}
We apply a dead axial traction to the outer boundary of the spherical cell from Case~I.
The magnitude of the applied traction is such that a homogeneous, uniformly swollen matrix would stretch uniaxially by $\lambda$, as measured from its swollen state.
Therefore, the applied traction is $(E/3)J_{0}^{-1/3}(\lambda - \lambda^{-2})(\bfN\cdot\mathbf e_z)\,\mathbf e_z$, per unit area of the swollen matrix, where $\bfN$ is the outward unit normal and $\mathbf e_z$ the loading axis.
The load is first applied to the seed cell with liquid content frozen, and is then held constant throughout droplet growth.
Exploiting axisymmetry about the loading axis and reflection symmetry across the equatorial plane, we simulate one quarter of the cell (Fig.~\ref{fig:cell}).
For the soft matrix ($E = 20.5$~kPa), we examine nominal stretches $\lambda = 1.1$ and $1.2$ in tension and $\lambda = 0.9$ and $0.8$ in compression.
At the end of growth, the actual far-field stretches measured at the pole of the soft cell are $1.0992$, $1.1989$, $0.9013$, and $0.8035$; for brevity we label each case by its nominal value.

\paragraph{Material parameters.} We choose a representative matrix of stiffness $E = 20.5$~kPa for this study. All other material parameters remain identical to Case~I.

\subsubsection{Results}
\begin{figure}[H]
\centering\includegraphics[width=\textwidth]{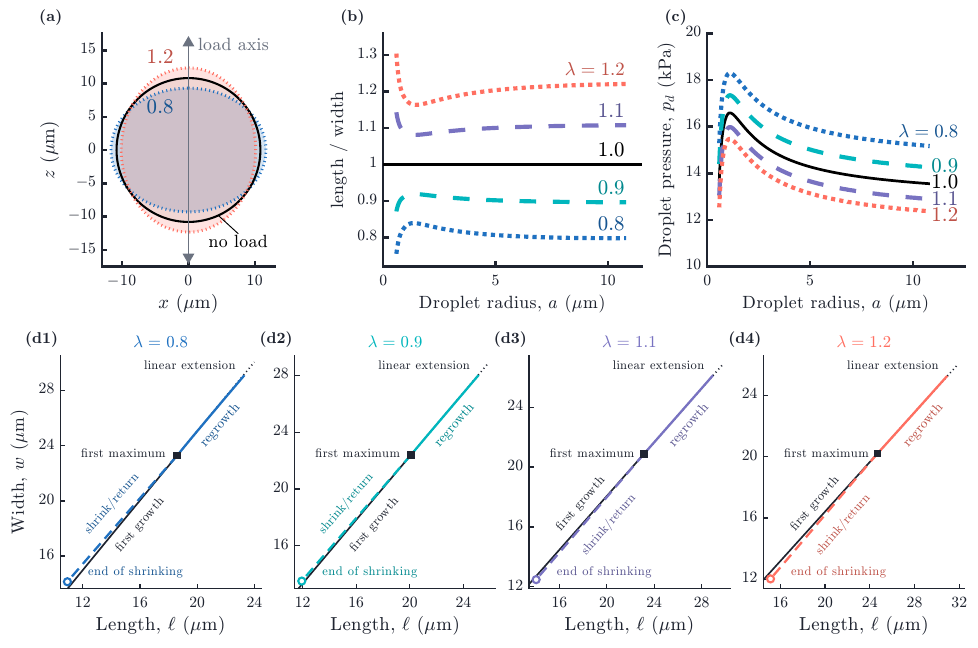}
\caption{Single droplet in a uniaxially loaded sample. (a) Equilibrium cross-sections of the soft droplet ($E = 20.5$~kPa) without load, under tension ($\lambda = 1.2$), and under compression ($\lambda = 0.8$). (b) Evolution of the droplet aspect ratio (axial length to equatorial width, $\ell/w$) during growth. (c) Evolution of the droplet pressure in the soft matrix. (d1--d4) Shrinking and regrowth at fixed load ($\lambda = 0.8$, $0.9$, $1.1$, $1.2$), in the width--length plane of \citet{kim2020extreme}: first growth (solid black, ending at the square) and its extension (dotted), shrinking (dashed; regrowth retraces it), end of shrinking (circle), and regrowth beyond the first maximum (solid, colored).}\label{fig:loaded}
\end{figure}

\paragraph{Monotonic growth under load.}
Because the final droplet volume is governed largely by the liquid budget of the cell, the droplet volume is virtually unaffected by loading.
The deformed droplets show clear deviations from spherical shape; the droplets are elongated in the direction of the applied tension and flattened in the transverse direction, and vice versa under applied compression (Fig.~\ref{fig:loaded}a).
The evolution of the droplet aspect ratio $\ell/w$ is shown in Fig.~\ref{fig:loaded}b for all five cases, including the unloaded case for reference.
The resulting aspect ratios are $1.108$ and $1.221$ in tension, and $0.897$ and $0.798$ in compression. A material sphere in the far field has the aspect ratio $\lambda^{3/2}$, that is, $1.15$ and $1.31$ in tension and $0.85$ and $0.72$ in compression, so the droplets deform less than the surrounding matrix.
Initially, loading the small seed produces a larger aspect-ratio distortion ($1.14$ and $1.30$ in tension; $0.87$ and $0.76$ in compression); during the first micrometer of growth the droplet rounds somewhat as capillary and local cavity stresses dominate, before approaching its steady aspect ratio as it expands into the loaded matrix.
Meanwhile, as expected, tension reduces the equilibrium droplet pressure in the sample, whereas compression elevates it (Fig.~\ref{fig:loaded}c).

\paragraph{Cyclic shrinking and regrowth.}
In the experiments of \citet{kim2020extreme}, droplets in stretched samples were thermally shrunk and regrown while their trajectories in the width-versus-length plane were monitored.
To examine how the aspect ratio evolves and its interplay with damage, we subject each equilibrated loaded droplet to a three-stage solubility cycle via $\chi$ at constant dead load, allowing each stage to reach full equilibrium:
(1)~lowering $\chi$ to $2.5469$ ($\phi_{sat} = 0.0357$) shrinks the droplet to $a = 6.49\,\mu$m  ($0.60$ of the first-growth radius);
(2)~restoring $\chi = 2.7554$ returns the droplet to its first-growth equilibrium; and
(3)~increasing $\chi$ to $3.1235$ ($\phi_{sat} = 0.0185$) expands the droplet beyond its prior maximum to $13.51\,\mu$m.
The results are shown in Fig.~\ref{fig:loaded}d1--d4.

During the shrinkage stage, the stretches relax and do not exceed their previous maximum values, leading to no new damage.
However, the material is softer due to the damaged region around the droplet wall and therefore the droplet takes a different unloading path, which is slightly more elongated in tension and flatter in compression. At the end of shrinking, the droplet pressure is $2.3$~kPa below its first-growth value at the same radius in all four cases.
In stage 2, when the droplet is grown back to its original size, the response is purely elastic with no new damage, and thus it takes the same path as unloading.
Finally, when the droplet grows beyond its original maximum size, it rejoins the first-growth line and continues along the extension of the first growth.
This result qualitatively agrees with the behavior reported by \citet{kim2020extreme} for cycled droplets.
The comparison is qualitative because their study uses a stiffer matrix ($E=333$~kPa) and our modeling does not take into account heat transfer or the temperature dependence of the mechanical properties of the matrix, all of which may play a role in the experiments.
Nonetheless, it is evident that damage around the droplet wall leads to different first-growth and shrinkage paths.

\subsection{Case III: Elastic Ripening in a Composite-Stiffness Matrix}\label{s6:ripening}
We finally examine multi-droplet ripening in a matrix that comprises two regions of different stiffness, motivated by the composite-stiffness-sample experiments of \citet{rosowski2020elastic}.
The droplets on either side initially grow from the supersaturated matrix. 
As growth slows, long-range transport from the stiffer side to the softer side drives elastic ripening.
This leads to closure of the droplets on the stiff side and growth of droplets on the softer side.
Physically, droplets on the stiff side carry higher elastic pressures than those on the soft side; the resulting chemical potential gradient drives liquid transport across the interface, dissolving stiff droplets sequentially to feed droplets on the soft side.
We investigate this process both without external load and under uniaxial tension and compression.

\subsubsection{Problem Setup}
\begin{figure}[t]
\centering\includegraphics[width=\textwidth]{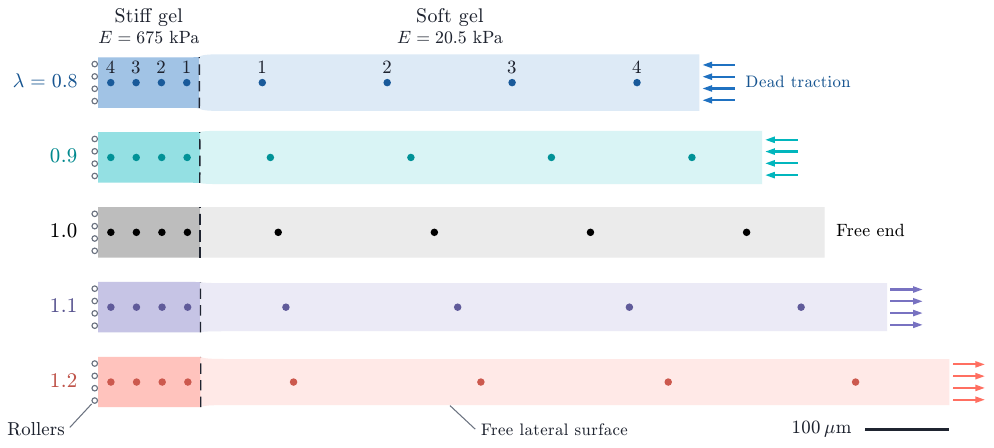}
\caption{Initial configurations of the five composite-stiffness matrices drawn to scale: soft side compressed to $\lambda = 0.8$ and $0.9$, unloaded, and stretched to $\lambda = 1.1$ and $1.2$ under dead axial traction. The domain is axisymmetric about the horizontal axis, and droplets are numbered outward from the stiffness interface (dashed).}\label{fig:geometry}
\end{figure}

\paragraph{Geometry and boundary conditions.}
To keep the problem computationally tractable, we simulate an axisymmetric system with droplets arranged along the axis.
Such an arrangement allows us to capture the key aspects of the process without re-creating the experimental setup with tens of droplets.
We consider a cylindrical column of radius $R_c = 30\,\mu$m in the swollen matrix, composed of a stiff side ($E = 675$~kPa) bonded to a soft side ($E = 20.5$~kPa) (Fig.~\ref{fig:geometry}).
Each side contains four droplets on the axis; the sizes of the soft and stiff sides are chosen so that the overall number density of droplets is consistent with Case~I (which, in turn, was motivated by experiments).
This results in a stiff side of length $\approx 120\,\mu$m and a soft side of length $\approx 742\,\mu$m.
All outer surfaces are impermeable.
The stiff end is constrained by rollers.
The lateral surface is traction-free, and in the uniaxial cases the soft end carries a dead axial traction $(E/3)J_0^{-1/3}(\lambda-\lambda^{-2})$ per unit area of the swollen matrix (with $E$ of the soft side), with nominal soft-side stretches $\lambda = 1.1$, $1.2$ (tension) and $0.9$, $0.8$ (compression).
As in Case~I, every droplet grows from a stress-free spherical nucleus of radius $r_0 = \gamma/(E/3)$, which is $0.018\,\mu$m on the stiff side and $0.585\,\mu$m on the soft side.
The load is applied to the nuclei with the liquid content frozen and is then held constant.
A droplet that dissolves back to its nucleus size is closed: its wall exchanges no more liquid with the matrix.

\subsubsection{Results}
\begin{figure}[H]
  \centering
  \includegraphics[width=\textwidth]{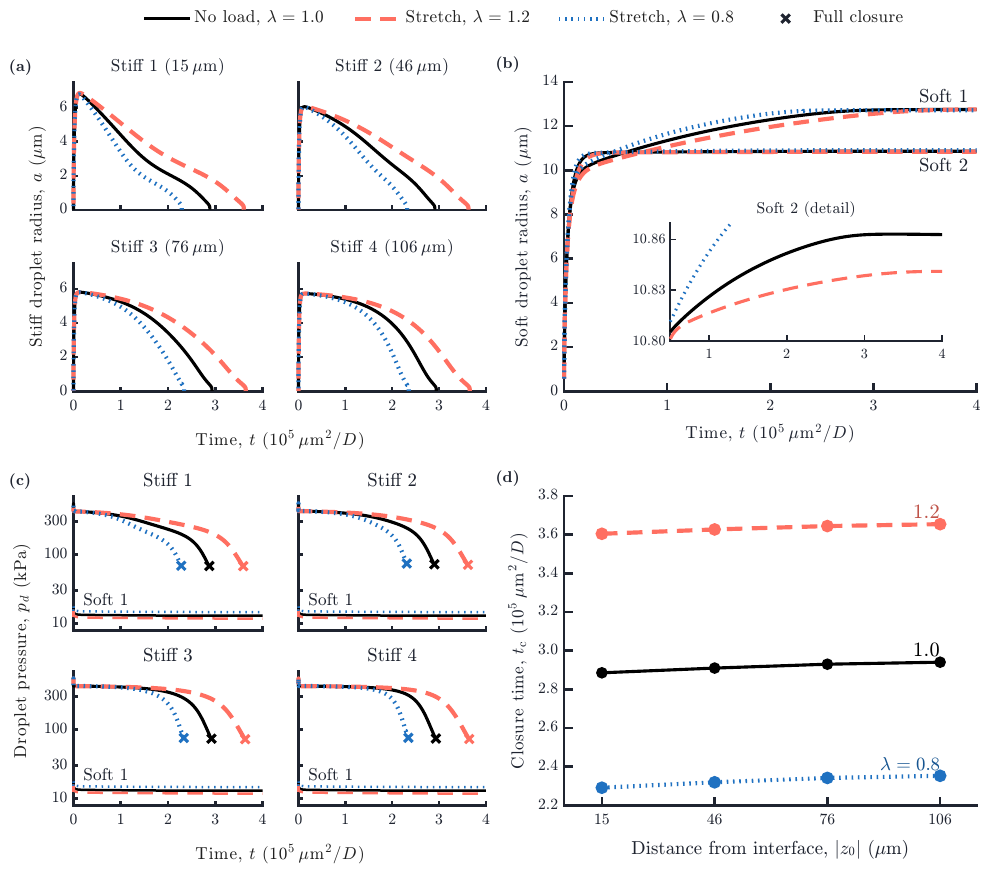}
  \caption{Elastic ripening across the stiffness interface without load, under tension ($\lambda = 1.2$) and under compression ($\lambda = 0.8$). (a) Radii of the four stiff droplets. The values in parentheses give their initial distances from the interface. (b) Radii of the two nearest soft droplets. The inset shows the small change in the radius of Soft~2 using the same units as the main plot. (c) Pressure of each stiff droplet on a logarithmic scale, with Soft~1 repeated for comparison. Crosses mark minimum pressure, right before full closure when the shrinking droplet returns to its nucleus radius $r_0$. (d) Full closure time $t_{\rm c}$ versus initial distance $|z_0|$ from the interface.}\label{fig:histories}
\end{figure}

\begin{figure}[H]
  \centering
  \includegraphics[width=\textwidth]{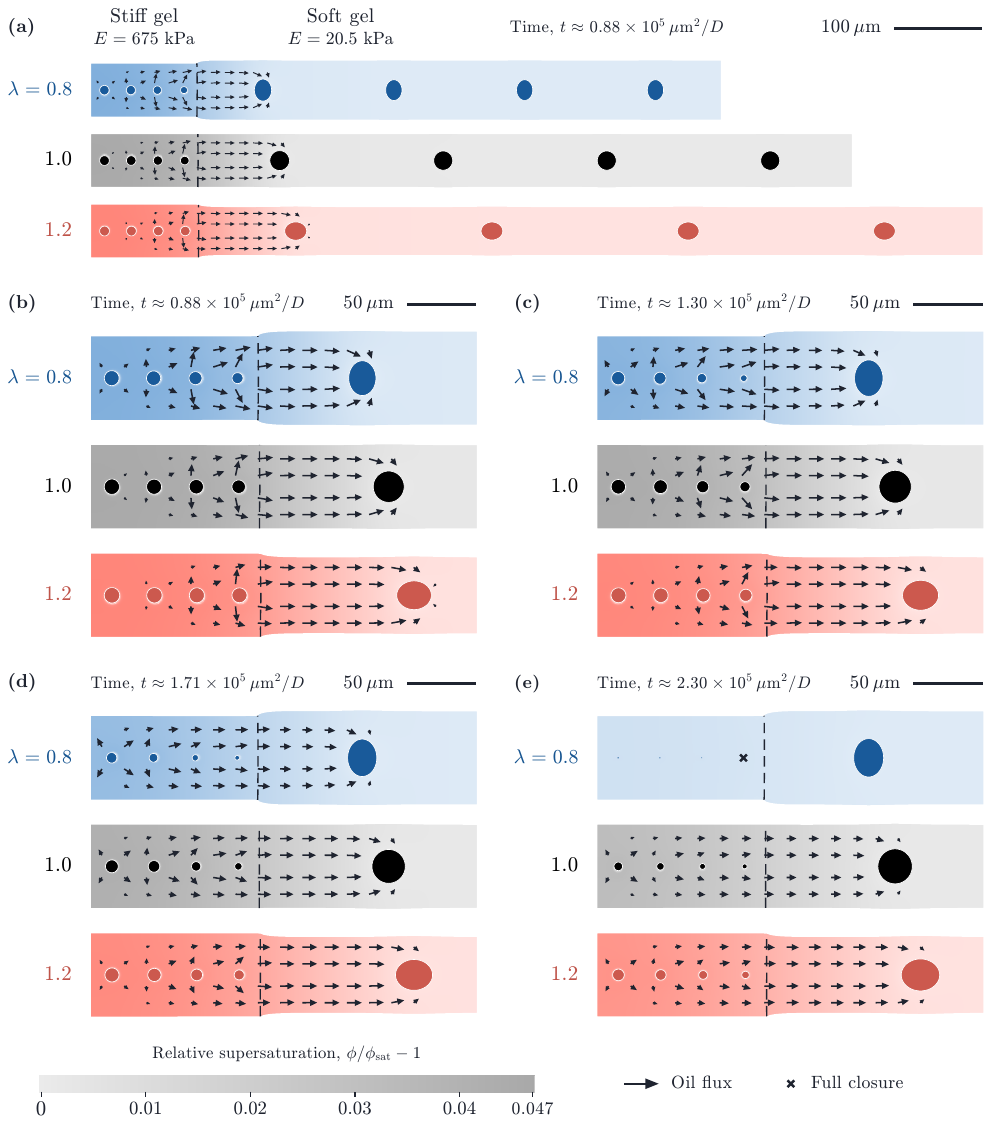}
  \caption{Liquid transport across the stiffness interface. (a) Full columns under compression (blue, $\lambda=0.8$), no load (gray, $\lambda=1$) and tension (coral, $\lambda=1.2$). (b--e) Enlarged views of the stiff matrix and the nearest soft-side droplet at four times. Darker matrix shading indicates higher relative supersaturation, $\phi/\phi_{sat}-1$, on a common grayscale for all loads. The dashed line marks the interface. The cross in (e) marks full closure of the nearest stiff-side droplet. Arrows point along $-\operatorname{grad}\mu$. (Arrow lengths are proportional to $|\operatorname{grad}\mu|$ up to a maximum of $11\,\mu\mathrm{m}$; arrows of length $\leq 2.5\,\mu\mathrm{m}$ are omitted.)}
  \label{fig:fields}
\end{figure}

\paragraph{Growth and ripening without load.}
Figure~\ref{fig:histories} shows the evolution of the four stiff droplets and the two soft droplets nearest to the interface in the unloaded column.
All droplets first grow from their nuclei, as in Case~I.
The droplets on the stiff side grow faster because of their smaller diffusion length and reach their maximum size at $t \approx 1.2$--$1.5\times 10^4\,\mu\mathrm{m}^2/D$, by which time the droplets on the soft side have reached about $90$--$95\%$ of their Case~I radius (Fig.~\ref{fig:histories}a,b).
The droplets farthest from the interface nearly reproduce Case~I on either side: the droplet on the stiff side peaks at $5.72\,\mu$m and the droplet on the soft side settles at $10.81\,\mu$m.
Notably, the stiff droplet closest to the interface grows larger than the other three ($6.81\,\mu$m against $5.72$--$6.04\,\mu$m), because at early times the soft matrix next to the interface is still supersaturated and supplies liquid to it.
Once the soft matrix near the interface is depleted, the flux across the interface reverses and elastic ripening begins.
Since the droplets on the stiff side carry a much higher pressure than the ones on the soft side, the resulting chemical potential gradient drives liquid from the stiff matrix into the soft matrix (see Fig.~\ref{fig:fields} for a visual representation of the flow).
The four stiff droplets dissolve sequentially in order of their distance from the interface (Fig.~\ref{fig:histories}a).

The pressure of a dissolving stiff droplet declines until it closes (Fig.~\ref{fig:histories}c).
Because the matrix around the droplet is damaged, it unloads along a softer path, as in the shrinking stage of Case~II.
Once the droplet reaches its nucleus size, we consider it closed and it does not release any more liquid.

On the soft side, the droplet closest to the interface takes up nearly all of the transferred liquid and reaches $12.72\,\mu$m by the time the last stiff droplet closes (Fig.~\ref{fig:histories}b).
The second soft droplet gains $0.05\,\mu$m, and the outer two remain at their Case~I radius.
After the stiff droplets have closed, the soft droplets continue to coarsen, but this process is far slower and may not lead to noticeable changes in size over a typical experimental window.

\paragraph{Effect of uniaxial tension and compression.}
Under load, the soft side is stretched axially by $1.099$ and $1.199$ in tension and by $0.901$ and $0.801$ in compression, while the stiff side, which carries the same force, deforms by less than $1\%$; as in Case~II, we label each case by its nominal value.
The load does not change the sequence of events, but it shifts the ripening times (Fig.~\ref{fig:histories}, for $\lambda = 0.8$ and $1.2$).
Compression speeds up the dissolution of the stiff droplets and tension slows it down.
Relative to the unloaded column, the stiff droplets close about $20\%$ and $11\%$ earlier at $\lambda = 0.8$ and $0.9$, and $12\%$ and $25\%$ later at $\lambda = 1.1$ and $1.2$ (Fig.~\ref{fig:histories}d, for $\lambda = 0.8$ and $1.2$).
The shift grows monotonically with the stretch of the soft side, and the same ordering holds at every stage of dissolution for all four stiff droplets.
The amount of liquid collected by the soft droplet closest to the interface is unaffected by the load: it reaches $12.69$--$12.73\,\mu$m in all five cases when the last stiff droplet closes (Fig.~\ref{fig:histories}b).

The load does not affect the thermodynamic driving force  significantly.
As in Case~II, tension lowers the pressure of the droplets on both sides and compression raises it (Fig.~\ref{fig:histories}c).
Because the axial load changes the pressures of the stiff and soft droplets by nearly the same amount, the pressure difference between the stiff and soft droplets farthest from the interface, taken at the maximum size of the stiff droplet, is $\approx 409$~kPa in all five cases.
During dissolution, the pressure of a stiff droplet at a given radius differs by less than $5$~kPa between the five cases.
Instead, the load changes the geometry of the soft matrix through which the liquid has to diffuse (Figs.~\ref{fig:geometry} and~\ref{fig:fields}a).
From compression $\lambda = 0.8$ to tension $\lambda = 1.2$, the distance from the stiffness interface to the nearest soft droplet increases from $65$ to $98\,\mu$m, and the radius of the soft column decreases from $33.4$ to $27.3\,\mu$m.
Since the mobility is taken to be a constant in the current configuration, both geometrical changes increase the diffusive resistance of the soft matrix under tension and reduce it under compression, consistent with the direction of the shift in the ripening times.

\section{Discussion, Conclusion, and Future Work}\label{conclusions}

We present a thermodynamically consistent, finite-strain theory for phase-separation-driven growth and ripening of liquid droplets in a fluid-saturated elastic network.
To our knowledge, this is the first work that resolves the finite-strain swelling and the irreversible, stretch-history-dependent damage of the matrix around each of several growing and dissolving droplets in a full-field (axisymmetric) solution, so that the droplet pressures and their dependence on growth history follow from the solution rather than being prescribed.
It is also, to our knowledge, the first full-field study of how applied tension and compression change elastic ripening: the load leaves the driving pressure difference essentially unchanged, which points to the geometry of the diffusion path in the soft matrix.
We apply the Principle of Virtual Power to derive the macro- and microscopic force balances; our formulation extends the virtual power approach to include interfacial energy storage as well and naturally yields the surface stress term. 
By applying the first and second laws of thermodynamics separately to the matrix, the interfaces, and every droplet, we obtain the constitutive laws and interfacial mass-transfer kinetics without ad hoc assumptions; the Lagrange multiplier enforcing droplet incompressibility emerges naturally as both the mechanical pressure exerted on the interface and the chemical potential of the droplet liquid.
The chemical equilibrium condition of uniform chemical potential everywhere gives a simple result: all droplets must have the same pressure.
We adopt a local damage model inspired by \citet{vernerey2018statistical} that captures the diffuse damage at the droplet--matrix wall as the droplets expand to enormous stretches.

We specialize the general framework, developed in \S2, to fluorinated oil in silicone elastomers---a model system pioneered by Style, Dufresne, and coworkers \citep{style2018liquid, rosowski2020elastic}---and test the predictions of the model against their observations.
For a single droplet growing from an elastocapillary-scale nucleus in a homogeneous matrix, the predicted equilibrium radius decreases with matrix stiffness over $E = 4.2$--$837$~kPa in close agreement with \citet{style2018liquid} (within 5--17\% of the measured means).
In soft samples, growth exhausts virtually all supersaturated liquid in the representative cell, indicating that the residual discrepancy lies in the liquid budget rather than in the elastic or damage constitutive description; in stiff samples, the elevated droplet pressure ($p_d \approx 1.89\,G$) enhances the solubility of the matrix and suppresses complete depletion.
Across all cases, droplet expansion generates a distributed damaged shell of normalized thickness $(r-a)/a \approx 0.09$, controlled solely by finite-strain kinematics and the damage initiation threshold.

There is no noticeable change in the droplet volume under the uniaxially applied loads that we consider, even though the applied loads serve to reduce (in tension) or enhance (in compression) the droplet pressure.
The droplet shapes, however, reflect the applied loading: elongating in tension and flattening in compression.
When the droplet is thermally shrunk and regrown at fixed load---a case inspired by the experiments of \citet{kim2020extreme}---the damaged shell preserves a mechanical memory of the droplet's largest prior size: below this maximum, damage remains frozen, the internal pressure drops below its first-growth value, and the droplet deforms more strongly toward the affine far-field limit, tracing a distinct branch in the width-versus-length plane before rejoining the first-growth curve once the prior maximum is exceeded.
This result provides further supporting evidence for the distributed nature of damage in extreme cavity expansion studied by \citet{kim2020extreme}, where cycled droplets in stretched samples exhibited path-dependent regrowth, with progressive bond breakage distributed around the droplet rather than localized at a crack tip.

In a composite-stiffness matrix, a single continuous simulation captures the entire life of the droplets: the stiff droplets grow to more than 300 times their seed radius and then dissolve sequentially, feeding the nearest soft droplets as observed by \citet{rosowski2020elastic}.
Uniaxial tension retards this elastic ripening whereas compression accelerates it: the stiff droplets close $11$--$20\%$ earlier in compression and $12$--$25\%$ later in tension.
Crucially, because the applied load shifts droplet pressures almost equally on both sides of the interface, the driving pressure difference remains nearly constant ($\Delta p \approx 409$~kPa), pointing to load-induced changes in the diffusion path length and cross-sectional geometry of the soft matrix as the primary mechanism governing the kinetic shift.

Several open questions merit future investigation.
First, the size of the droplets, and in turn their dynamics, depends crucially on their number density; however, why the number density scales linearly with stiffness remains an open question.
Given that there is damage involved in this process, it is likely that the number density is driven by local defects rather than a global energy minimization criterion.
Second, on a related note, a deeper understanding of the nucleation process will enable integration of the nucleation mechanism into the theory \cite{KOTHARI2026105800} and can lead to a unified theory of phase separation by nucleation and growth and by spinodal decomposition.
Third, despite the extreme expansion of the cavities relative to the seed, their size remains below the threshold where macroscopic crack propagation takes place.
In this work, we capture this through a local damage model that depends on the damage parameters $I_c$ and $\beta$. 
More investigation is necessary to connect these parameters to standard mechanical testing and to establish a connection between such distributed damage and its transition into localized damage that is typically described by fracture nucleation and propagation theories.
Finally, capturing a much larger number of droplets undergoing extreme deformations in a full 3D setting requires more extensive computational modeling, which is left for a future work.

\section*{Acknowledgements}
M.K. acknowledges support from the National Science Foundation CAREER Award (CMMI-2543637) and DEVCOM Army Research Laboratory (Award Number: W911NF-26-1-A041).
\section*{Declaration of Interest}
Declarations of interest: none.

\appendix

\makeatletter
\@addtoreset{figure}{section}
\@addtoreset{table}{section}
\makeatother
\renewcommand{\appendixname}{Appendix}


\section{General form of the Principle of Virtual Power for a body with a sharp interface}
\label{app:pvp}
This appendix presents a general formulation of the Principle of Virtual Power with power expenditures conjugate to $\vtil$, $\nabla\vtil$, $\phitil$ and $\nabla\phitil$ on every part of the region\footnote{The development should feature the virtual rate of every kinematic descriptor, including $\vtil$ itself, but we leave out of the internal power a term conjugate to $\vtil$, already knowing that objectivity would disallow it.}, derives the resulting balances, and shows how they reduce to \eqref{s2:balB}.
The general approach considers contributions to internal power from both volumetric and surface terms, and to external power from volumetric, surface, and line terms.
To keep the presentation tractable, we leave out damage as a variable, but its inclusion is discussed at the end.
All integrals, gradients and divergences are referential, and the notation is that of \S\ref{s2:pvp} and Table~\ref{tab:geometry}.

\subsection{Geometry and notation}

The boundary $\partial\mathcal B$ consists of the interface patch $\patch_{\rm R}$ and the remainder $\partial\mathcal B\setminus\patch_{\rm R}$, which meet along the edge $\partial\patch_{\rm R}$, assumed to be a smooth closed curve. Both surfaces are smooth, but they may meet at an angle along $\partial\patch_{\rm R}$. If $\patch_{\rm R}$ is the entire interface of a droplet, it has no edge and all terms on $\partial\patch_{\rm R}$ are absent.

As in the main text, $\bfN$ is the outward unit normal of $\partial\mathcal B$, $\Isurf=\id-\bfN\otimes\bfN$ is the tangential projection, and $\bfnu_{\rm R}$ is the unit vector tangent to $\patch_{\rm R}$, normal to $\partial\patch_{\rm R}$ and pointing out of $\patch_{\rm R}$. We need two more vectors on $\partial\patch_{\rm R}$: the unit tangent $\boldsymbol{\tau}_{\rm R}$, and the unit vector $\bar{\bfnu}_{\rm R}$ tangent to $\partial\mathcal B\setminus\patch_{\rm R}$, normal to $\partial\patch_{\rm R}$ and pointing out of $\partial\mathcal B\setminus\patch_{\rm R}$. Along $\partial\patch_{\rm R}$, $\bfN$ denotes the normal of the patch, so that $\boldsymbol{\tau}_{\rm R}$, $\bfnu_{\rm R}$ and $\bfN$ are mutually orthogonal. Derivatives along $\bfN$, $\bfnu_{\rm R}$ and $\boldsymbol{\tau}_{\rm R}$ are written $\partial_{\bfN}$, $\partial_{\bfnu_{\rm R}}$ and $\partial_{\boldsymbol{\tau}_{\rm R}}$. The surface gradients are $\sgrad\phitil=\Isurf\nabla\phitil$ and $\sgrad\vtil=(\nabla\vtil)\Isurf$, and $\Div_s$ is the corresponding surface divergence.

\subsection{Virtual powers}

The internal virtual power is
\begin{multline}
	\Pint(\mathcal B\cup\patch_{\rm R})=\int_{\mathcal B}\Big(\bfP:\nabla\vtil+\pi\,\phitil+\bfxi\cdot\nabla\phitil\Big)\dVR\\
	+\int_{\patch_{\rm R}}\Big(\bSig_{\rm R}:\nabla\vtil+\pi_\Gamma\,\phitil+\bfk\cdot\nabla\phitil\Big)\dAR, \label{app:Pint}
\end{multline}
where $\bfP$, $\pi$, $\bfxi$ and $\bSig_{\rm R}$ are the stresses and microstresses of \S\ref{s2:pvp}, and $\pi_\Gamma$ and $\bfk$ are the scalar and vector microstresses of the interface per unit reference area, power conjugate to $\phitil$ and $\nabla\phitil$ on $\patch_{\rm R}$. The full gradients, and not only their tangential parts, appear in the interfacial term. We therefore place no restriction on $\bSig_{\rm R}\bfN$ or $\bfk\cdot\bfN$ at this stage; their values follow from the principle.

The external virtual power is
\begin{multline}
	\Pext(\mathcal B\cup\patch_{\rm R})=\int_{\mathcal B}\Big(\bfb_{\rm R}\cdot\vtil+\boldsymbol{\Lambda}:\nabla\vtil+\alpha\,\phitil+\bfbeta\cdot\nabla\phitil\Big)\dVR\\
	+\int_{\partial\mathcal B\setminus\patch_{\rm R}}\Big(\bft_{\rm R}\cdot\vtil+\boldsymbol{\Lambda}_{\partial\mathcal B}:\nabla\vtil+\zeta\,\phitil+\bfpi_{\partial\mathcal B}\cdot\nabla\phitil\Big)\dAR\\
	+\int_{\patch_{\rm R}}\Big(\bfg_{\rm R}\cdot\vtil+\boldsymbol{\Lambda}_{\patch}:\nabla\vtil+\zeta_{\patch}\,\phitil+\bfpi_{\patch}\cdot\nabla\phitil\Big)\dAR\\
	+\oint_{\partial\patch_{\rm R}}\Big(\bff_{\rm R}\cdot\vtil+\boldsymbol{\Lambda}_{\partial\patch}:\nabla\vtil+\zeta_{\partial\patch}\,\phitil+\bfpi_{\partial\patch}\cdot\nabla\phitil\Big)\,dL_{\rm R}, \label{app:Pext}
\end{multline}
where $\bfb_{\rm R}$, $\alpha$, $\bft_{\rm R}$, $\zeta$, $\bfg_{\rm R}$ and $\bff_{\rm R}$ are the external forces and microforces of \S\ref{s2:pvp}, and $\zeta_{\patch}$ is the scalar microtraction on the patch, which \eqref{s2:PextB} writes with the same symbol $\zeta$. The remaining terms are absent from \eqref{s2:PextB}: the tensors $\boldsymbol{\Lambda}$, $\boldsymbol{\Lambda}_{\partial\mathcal B}$, $\boldsymbol{\Lambda}_{\patch}$ and $\boldsymbol{\Lambda}_{\partial\patch}$ are power conjugate to $\nabla\vtil$ in $\mathcal B$, on $\partial\mathcal B\setminus\patch_{\rm R}$, on $\patch_{\rm R}$ and on $\partial\patch_{\rm R}$, respectively; the vectors $\bfbeta$, $\bfpi_{\partial\mathcal B}$, $\bfpi_{\patch}$ and $\bfpi_{\partial\patch}$ are power conjugate to $\nabla\phitil$ on the same parts; and $\zeta_{\partial\patch}$ is a scalar microtraction on the edge per unit reference length. Table~\ref{app:tab:conjugates} collects all the terms. The principle requires $\Pint=\Pext$ for all $\vtil$ and $\phitil$.

\begin{table}[h]
\centering
\caption{Integrands of the internal and external virtual powers. Each row is a region with its measure, and each column is a virtual rate; a dash indicates that no expenditure is included.}
\label{app:tab:conjugates}
\renewcommand{\arraystretch}{1.3}
\begin{tabular}{@{}llcccc@{}}
\toprule
 & Region & $\vtil$ & $\nabla\vtil$ & $\phitil$ & $\nabla\phitil$ \\
\midrule
Internal & $\mathcal B$, $dV_{\rm R}$ & -- & $\bfP:\nabla\vtil$ & $\pi\,\phitil$ & $\bfxi\cdot\nabla\phitil$ \\
         & $\patch_{\rm R}$, $dA_{\rm R}$ & -- & $\bSig_{\rm R}:\nabla\vtil$ & $\pi_\Gamma\,\phitil$ & $\bfk\cdot\nabla\phitil$ \\
\midrule
External & $\mathcal B$, $dV_{\rm R}$ & $\bfb_{\rm R}\cdot\vtil$ & $\boldsymbol{\Lambda}:\nabla\vtil$ & $\alpha\,\phitil$ & $\bfbeta\cdot\nabla\phitil$ \\
         & $\partial\mathcal B\setminus\patch_{\rm R}$, $dA_{\rm R}$ & $\bft_{\rm R}\cdot\vtil$ & $\boldsymbol{\Lambda}_{\partial\mathcal B}:\nabla\vtil$ & $\zeta\,\phitil$ & $\bfpi_{\partial\mathcal B}\cdot\nabla\phitil$ \\
         & $\patch_{\rm R}$, $dA_{\rm R}$ & $\bfg_{\rm R}\cdot\vtil$ & $\boldsymbol{\Lambda}_{\patch}:\nabla\vtil$ & $\zeta_{\patch}\,\phitil$ & $\bfpi_{\patch}\cdot\nabla\phitil$ \\
         & $\partial\patch_{\rm R}$, $dL_{\rm R}$ & $\bff_{\rm R}\cdot\vtil$ & $\boldsymbol{\Lambda}_{\partial\patch}:\nabla\vtil$ & $\zeta_{\partial\patch}\,\phitil$ & $\bfpi_{\partial\patch}\cdot\nabla\phitil$ \\
\bottomrule
\end{tabular}
\end{table}

\subsection{Identities}

On a surface, the tangential derivatives of a field are fixed by its values on the surface, whereas its normal derivative is not. We therefore separate the two. On $\partial\mathcal B$, any vector $\mathbf{a}$ and any tensor $\mathbf{T}$ satisfy
\begin{align}
	\mathbf{a}\cdot\nabla\phitil&=(\Isurf\mathbf{a})\cdot\sgrad\phitil+(\mathbf{a}\cdot\bfN)\,\partial_{\bfN}\phitil, \label{app:dec1}\\
	\mathbf{T}:\nabla\vtil&=(\mathbf{T}\Isurf):\sgrad\vtil+(\mathbf{T}\bfN)\cdot\partial_{\bfN}\vtil. \label{app:dec2}
\end{align}
The tangential terms can be integrated by parts. On the patch, the surface divergence theorem gives
\begin{align}
	\int_{\patch_{\rm R}}(\Isurf\mathbf{a})\cdot\sgrad\phitil\dAR&=\oint_{\partial\patch_{\rm R}}(\mathbf{a}\cdot\bfnu_{\rm R})\,\phitil\,dL_{\rm R}-\int_{\patch_{\rm R}}\Div_s(\Isurf\mathbf{a})\,\phitil\dAR, \label{app:sdt1}\\
	\int_{\patch_{\rm R}}(\mathbf{T}\Isurf):\sgrad\vtil\dAR&=\oint_{\partial\patch_{\rm R}}(\mathbf{T}\bfnu_{\rm R})\cdot\vtil\,dL_{\rm R}-\int_{\patch_{\rm R}}\Div_s(\mathbf{T}\Isurf)\cdot\vtil\dAR. \label{app:sdt2}
\end{align}
The same identities hold on $\partial\mathcal B\setminus\patch_{\rm R}$, which has the same edge, with $\bar{\bfnu}_{\rm R}$ in place of $\bfnu_{\rm R}$.

\subsection{Macroscopic force balances}

Set $\phitil=0$. The divergence theorem on $\mathcal B$ gives
\begin{equation}
	\int_{\mathcal B}\bfP:\nabla\vtil\dVR=\int_{\partial\mathcal B}(\bfP\bfN)\cdot\vtil\dAR-\int_{\mathcal B}\Div\bfP\cdot\vtil\dVR,
\end{equation}
and \eqref{app:dec2} and \eqref{app:sdt2} with $\mathbf{T}=\bSig_{\rm R}$ give
\begin{multline}
	\int_{\patch_{\rm R}}\bSig_{\rm R}:\nabla\vtil\dAR=\int_{\patch_{\rm R}}(\bSig_{\rm R}\bfN)\cdot\partial_{\bfN}\vtil\dAR
	+\oint_{\partial\patch_{\rm R}}(\bSig_{\rm R}\bfnu_{\rm R})\cdot\vtil\,dL_{\rm R}\\
	-\int_{\patch_{\rm R}}\Div_s(\bSig_{\rm R}\Isurf)\cdot\vtil\dAR.
\end{multline}
The external terms are treated in the same way: $\boldsymbol{\Lambda}$ as $\bfP$; $\boldsymbol{\Lambda}_{\patch}$ as $\bSig_{\rm R}$; $\boldsymbol{\Lambda}_{\partial\mathcal B}$ as $\bSig_{\rm R}$ but on $\partial\mathcal B\setminus\patch_{\rm R}$, with $\bar{\bfnu}_{\rm R}$ in place of $\bfnu_{\rm R}$; and $\boldsymbol{\Lambda}_{\partial\patch}:\nabla\vtil$ is resolved along $\boldsymbol{\tau}_{\rm R}$, $\bfnu_{\rm R}$ and $\bfN$, with its $\boldsymbol{\tau}_{\rm R}$ part integrated by parts along the closed curve.
Substituting in $\Pint-\Pext=0$ gives
\begin{align}
	0={}&-\int_{\mathcal B}\Big[\Div(\bfP-\boldsymbol{\Lambda})+\bfb_{\rm R}\Big]\cdot\vtil\dVR \notag\\
	&+\int_{\partial\mathcal B\setminus\patch_{\rm R}}\Big[(\bfP-\boldsymbol{\Lambda})\bfN-\bft_{\rm R}+\Div_s(\boldsymbol{\Lambda}_{\partial\mathcal B}\Isurf)\Big]\cdot\vtil\dAR-\int_{\partial\mathcal B\setminus\patch_{\rm R}}(\boldsymbol{\Lambda}_{\partial\mathcal B}\bfN)\cdot\partial_{\bfN}\vtil\dAR \notag\\
	&+\int_{\patch_{\rm R}}\Big[(\bfP-\boldsymbol{\Lambda})\bfN-\Div_s\big[(\bSig_{\rm R}-\boldsymbol{\Lambda}_{\patch})\Isurf\big]-\bfg_{\rm R}\Big]\cdot\vtil\dAR \notag\\
	&+\int_{\patch_{\rm R}}\Big[(\bSig_{\rm R}-\boldsymbol{\Lambda}_{\patch})\bfN\Big]\cdot\partial_{\bfN}\vtil\dAR \notag\\
	&+\oint_{\partial\patch_{\rm R}}\Big[(\bSig_{\rm R}-\boldsymbol{\Lambda}_{\patch})\bfnu_{\rm R}-\boldsymbol{\Lambda}_{\partial\mathcal B}\bar{\bfnu}_{\rm R}-\bff_{\rm R}+\partial_{\boldsymbol{\tau}_{\rm R}}\big(\boldsymbol{\Lambda}_{\partial\patch}\boldsymbol{\tau}_{\rm R}\big)\Big]\cdot\vtil\,dL_{\rm R} \notag\\
	&-\oint_{\partial\patch_{\rm R}}\Big[(\boldsymbol{\Lambda}_{\partial\patch}\bfnu_{\rm R})\cdot\partial_{\bfnu_{\rm R}}\vtil+(\boldsymbol{\Lambda}_{\partial\patch}\bfN)\cdot\partial_{\bfN}\vtil\Big]\,dL_{\rm R}. \label{app:collectedv}
\end{align}
Choosing $\vtil$ supported first in the interior of $\mathcal B$, then on each surface away from the edge, and finally near the edge, and noting that the value of $\vtil$ on a surface or curve and its derivatives off that surface or curve can be prescribed independently, each coefficient in \eqref{app:collectedv} vanishes.
The coefficients of the normal and transverse derivatives of $\vtil$ give
\begin{align}
	\boldsymbol{\Lambda}_{\partial\mathcal B}\bfN&=\bfzero\quad\text{on }\partial\mathcal B\setminus\patch_{\rm R}, & (\bSig_{\rm R}-\boldsymbol{\Lambda}_{\patch})\bfN&=\bfzero\quad\text{on }\patch_{\rm R}, \label{app:SigTang}\\
	\boldsymbol{\Lambda}_{\partial\patch}\bfnu_{\rm R}&=\bfzero, & \boldsymbol{\Lambda}_{\partial\patch}\bfN&=\bfzero\quad\text{on }\partial\patch_{\rm R},
\end{align}
and the coefficients of $\vtil$ give
\begin{align}
	\Div(\bfP-\boldsymbol{\Lambda})+\bfb_{\rm R}&=\bfzero&&\text{in }\mathcal B, \label{app:force1}\\
	(\bfP-\boldsymbol{\Lambda})\bfN&=\bft_{\rm R}-\Div_s(\boldsymbol{\Lambda}_{\partial\mathcal B}\Isurf)&&\text{on }\partial\mathcal B\setminus\patch_{\rm R},\\
	(\bfP-\boldsymbol{\Lambda})\bfN&=\Div_s\big[(\bSig_{\rm R}-\boldsymbol{\Lambda}_{\patch})\Isurf\big]+\bfg_{\rm R}&&\text{on }\patch_{\rm R}, \label{app:force2}\\
	(\bSig_{\rm R}-\boldsymbol{\Lambda}_{\patch})\bfnu_{\rm R}&=\bff_{\rm R}+\boldsymbol{\Lambda}_{\partial\mathcal B}\bar{\bfnu}_{\rm R}-\partial_{\boldsymbol{\tau}_{\rm R}}\big(\boldsymbol{\Lambda}_{\partial\patch}\boldsymbol{\tau}_{\rm R}\big)&&\text{on }\partial\patch_{\rm R}. \label{app:force3}
\end{align}
When the external tensors vanish, \eqref{app:force3} identifies the line force on the edge of the patch as the surface stress acting across the edge.

\subsection{Microforce balances}

Set $\vtil=\bfzero$. The divergence theorem on $\mathcal B$ gives
\begin{equation}
	\int_{\mathcal B}(\bfxi-\bfbeta)\cdot\nabla\phitil\dVR=\int_{\partial\mathcal B}(\bfxi-\bfbeta)\cdot\bfN\,\phitil\dAR
	-\int_{\mathcal B}\Div(\bfxi-\bfbeta)\,\phitil\dVR. \label{app:ibpB}
\end{equation}
On $\partial\mathcal B\setminus\patch_{\rm R}$, \eqref{app:dec1} and \eqref{app:sdt1} with $\mathbf{a}=\bfpi_{\partial\mathcal B}$ give
\begin{multline}
	\int_{\partial\mathcal B\setminus\patch_{\rm R}}\bfpi_{\partial\mathcal B}\cdot\nabla\phitil\dAR=\int_{\partial\mathcal B\setminus\patch_{\rm R}}(\bfpi_{\partial\mathcal B}\cdot\bfN)\,\partial_{\bfN}\phitil\dAR+\oint_{\partial\patch_{\rm R}}(\bfpi_{\partial\mathcal B}\cdot\bar{\bfnu}_{\rm R})\,\phitil\,dL_{\rm R}\\
	-\int_{\partial\mathcal B\setminus\patch_{\rm R}}\Div_s(\Isurf\bfpi_{\partial\mathcal B})\,\phitil\dAR. \label{app:ibpG}
\end{multline}
On the patch, the internal term in $\bfk$ and the external term in $\bfpi_{\patch}$ have the same form, and \eqref{app:dec1} and \eqref{app:sdt1} with $\mathbf{a}=\bfk-\bfpi_{\patch}$ give
\begin{multline}
	\int_{\patch_{\rm R}}(\bfk-\bfpi_{\patch})\cdot\nabla\phitil\dAR=\int_{\patch_{\rm R}}(\bfk-\bfpi_{\patch})\cdot\bfN\,\partial_{\bfN}\phitil\dAR+\oint_{\partial\patch_{\rm R}}(\bfk-\bfpi_{\patch})\cdot\bfnu_{\rm R}\,\phitil\,dL_{\rm R}\\
	-\int_{\patch_{\rm R}}\Div_s\big[\Isurf(\bfk-\bfpi_{\patch})\big]\,\phitil\dAR. \label{app:ibpA}
\end{multline}
On the edge, $\nabla\phitil$ is resolved along $\boldsymbol{\tau}_{\rm R}$, $\bfnu_{\rm R}$ and $\bfN$, and integration by parts along the closed curve gives
\begin{multline}
	\oint_{\partial\patch_{\rm R}}\bfpi_{\partial\patch}\cdot\nabla\phitil\,dL_{\rm R}=\oint_{\partial\patch_{\rm R}}\Big[(\bfpi_{\partial\patch}\cdot\bfnu_{\rm R})\,\partial_{\bfnu_{\rm R}}\phitil+(\bfpi_{\partial\patch}\cdot\bfN)\,\partial_{\bfN}\phitil\Big]\,dL_{\rm R}\\
	-\oint_{\partial\patch_{\rm R}}\partial_{\boldsymbol{\tau}_{\rm R}}\big(\bfpi_{\partial\patch}\cdot\boldsymbol{\tau}_{\rm R}\big)\,\phitil\,dL_{\rm R}. \label{app:ibpC}
\end{multline}
Substituting \eqref{app:ibpB}--\eqref{app:ibpC} in $\Pint-\Pext=0$ gives
\begin{align}
	0={}&-\int_{\mathcal B}\Big[\Div(\bfxi-\bfbeta)-\pi+\alpha\Big]\phitil\dVR \notag\\
	&+\int_{\partial\mathcal B\setminus\patch_{\rm R}}\Big[(\bfxi-\bfbeta)\cdot\bfN-\zeta+\Div_s(\Isurf\bfpi_{\partial\mathcal B})\Big]\phitil\dAR-\int_{\partial\mathcal B\setminus\patch_{\rm R}}(\bfpi_{\partial\mathcal B}\cdot\bfN)\,\partial_{\bfN}\phitil\dAR \notag\\
	&+\int_{\patch_{\rm R}}\Big[(\bfxi-\bfbeta)\cdot\bfN-\zeta_{\patch}+\pi_\Gamma-\Div_s\big[\Isurf(\bfk-\bfpi_{\patch})\big]\Big]\phitil\dAR
	+\int_{\patch_{\rm R}}(\bfk-\bfpi_{\patch})\cdot\bfN\,\partial_{\bfN}\phitil\dAR \notag\\
	&+\oint_{\partial\patch_{\rm R}}\Big[(\bfk-\bfpi_{\patch})\cdot\bfnu_{\rm R}-\bfpi_{\partial\mathcal B}\cdot\bar{\bfnu}_{\rm R}-\zeta_{\partial\patch}+\partial_{\boldsymbol{\tau}_{\rm R}}\big(\bfpi_{\partial\patch}\cdot\boldsymbol{\tau}_{\rm R}\big)\Big]\phitil\,dL_{\rm R} \notag\\
	&-\oint_{\partial\patch_{\rm R}}\Big[(\bfpi_{\partial\patch}\cdot\bfnu_{\rm R})\,\partial_{\bfnu_{\rm R}}\phitil+(\bfpi_{\partial\patch}\cdot\bfN)\,\partial_{\bfN}\phitil\Big]\,dL_{\rm R}. \label{app:collected}
\end{align}
As before, each coefficient in \eqref{app:collected} vanishes. The coefficients of the normal and transverse derivatives of $\phitil$ give
\begin{align}
	\bfpi_{\partial\mathcal B}\cdot\bfN&=0\quad\text{on }\partial\mathcal B\setminus\patch_{\rm R}, & (\bfk-\bfpi_{\patch})\cdot\bfN&=0\quad\text{on }\patch_{\rm R}, \label{app:forced1}\\
	\bfpi_{\partial\patch}\cdot\bfnu_{\rm R}&=0, & \bfpi_{\partial\patch}\cdot\bfN&=0\quad\text{on }\partial\patch_{\rm R}, \label{app:forced2}
\end{align}
and the coefficients of $\phitil$ give the microforce balances
\begin{align}
	\Div(\bfxi-\bfbeta)-\pi+\alpha&=0&&\text{in }\mathcal B, \label{app:micro1}\\
	(\bfxi-\bfbeta)\cdot\bfN&=\zeta-\Div_s(\Isurf\bfpi_{\partial\mathcal B})&&\text{on }\partial\mathcal B\setminus\patch_{\rm R}, \label{app:micro2}\\
	(\bfxi-\bfbeta)\cdot\bfN&=\Div_s\big[\Isurf(\bfk-\bfpi_{\patch})\big]-\pi_\Gamma+\zeta_{\patch}&&\text{on }\patch_{\rm R}, \label{app:micro3}\\
	(\bfk-\bfpi_{\patch})\cdot\bfnu_{\rm R}&=\zeta_{\partial\patch}+\bfpi_{\partial\mathcal B}\cdot\bar{\bfnu}_{\rm R}-\partial_{\boldsymbol{\tau}_{\rm R}}\big(\bfpi_{\partial\patch}\cdot\boldsymbol{\tau}_{\rm R}\big)&&\text{on }\partial\patch_{\rm R}. \label{app:micro4}
\end{align}
The second of \eqref{app:forced1} constrains only the difference $\bfk-\bfpi_{\patch}$, because an external expenditure conjugate to $\nabla\phitil$ was included on the patch.

\subsection{Reduction to the balances of the main text}

\paragraph{Redundant expenditures.}
By \eqref{app:forced1} and \eqref{app:forced2}, $\bfpi_{\partial\mathcal B}$ is tangent to $\partial\mathcal B\setminus\patch_{\rm R}$ and $\bfpi_{\partial\patch}$ is tangent to $\partial\patch_{\rm R}$.
These tangential expenditures need not vanish, but they introduce nothing new: integrated by parts, their power takes the form of the scalar microtractions already present in \eqref{app:Pext} and adds to them.
For the tangential part of $\bfpi_{\patch}$, \eqref{app:sdt1} gives, for every $\phitil$,
\begin{equation}
	\int_{\patch_{\rm R}}(\Isurf\bfpi_{\patch})\cdot\nabla\phitil\dAR=\int_{\patch_{\rm R}}\bigl[-\Div_s(\Isurf\bfpi_{\patch})\bigr]\,\phitil\dAR+\oint_{\partial\patch_{\rm R}}(\bfpi_{\patch}\cdot\bfnu_{\rm R})\,\phitil\,dL_{\rm R},
\end{equation}
which is the power of a scalar microtraction $-\Div_s(\Isurf\bfpi_{\patch})$ on the patch and a scalar microtraction $\bfpi_{\patch}\cdot\bfnu_{\rm R}$ on the edge.
Expenditures of these two types are already present in \eqref{app:Pext} through $\zeta_{\patch}$ and $\zeta_{\partial\patch}$.
The same holds for $\bfbeta$ through \eqref{app:ibpB}, for $\bfpi_{\partial\mathcal B}$ through \eqref{app:ibpG}, and for $\bfpi_{\partial\patch}$ through \eqref{app:ibpC}.
Likewise, $\boldsymbol{\Lambda}$ is equivalent to a body force $-\Div\boldsymbol{\Lambda}$ and a traction $\boldsymbol{\Lambda}\bfN$, $\boldsymbol{\Lambda}_{\partial\mathcal B}$ and the tangential part of $\boldsymbol{\Lambda}_{\patch}$ to tractions and line forces, and $\boldsymbol{\Lambda}_{\partial\patch}$ to a line force.
All these expenditures are therefore absorbed into the loads already present in \eqref{app:Pext} and omitted without loss of generality.

\paragraph{Normal expenditures on the patch.}
The normal parts $\bfpi_{\patch}\cdot\bfN$ and $\boldsymbol{\Lambda}_{\patch}\bfN$ are not redundant, since they expend power on the normal derivatives of $\phitil$ and $\vtil$, which no traction does.
We assume that no external agency acts on these derivatives and set both to zero.
The second equations of \eqref{app:forced1} and \eqref{app:SigTang} then give
\begin{equation}\label{app:tangential}
	\bfk\cdot\bfN=0,\qquad \bSig_{\rm R}\bfN=\bfzero\qquad\text{on }\patch_{\rm R}.
\end{equation}
The surface stress and the vector microstress of the interface are thus tangential as a consequence of the principle and of the absence of external expenditures on the normal derivatives, and not by assumption on their form.

\paragraph{Reduced balances.}
With these expenditures omitted, \eqref{app:force1}--\eqref{app:force3} become
\begin{align}
	\Div\bfP+\bfb_{\rm R}&=\bfzero\quad\text{in }\mathcal B, & \bfP\bfN&=\bft_{\rm R}\quad\text{on }\partial\mathcal B\setminus\patch_{\rm R}, \label{app:redv1}\\
	\bfP\bfN&=\Div_s\bSig_{\rm R}+\bfg_{\rm R}\quad\text{on }\patch_{\rm R}, & \bSig_{\rm R}\bfnu_{\rm R}&=\bff_{\rm R}\quad\text{on }\partial\patch_{\rm R}, \label{app:redv2}
\end{align}
and \eqref{app:micro1}--\eqref{app:micro4} become
\begin{align}
	\Div\bfxi-\pi+\alpha&=0\quad\text{in }\mathcal B, & \bfxi\cdot\bfN&=\zeta\quad\text{on }\partial\mathcal B\setminus\patch_{\rm R}, \label{app:red1}\\
	\bfxi\cdot\bfN&=\Div_s\bfk-\pi_\Gamma+\zeta_{\patch}\quad\text{on }\patch_{\rm R}, & \bfk\cdot\bfnu_{\rm R}&=\zeta_{\partial\patch}\quad\text{on }\partial\patch_{\rm R}. \label{app:red2}
\end{align}
Equations \eqref{app:redv1}, \eqref{app:redv2} and the second of \eqref{app:tangential} are the macroscopic balances \eqref{bolm}, \eqref{cauchy-law}, \eqref{s2:wallforce}, \eqref{s2:linelaw} and \eqref{s2:Sigman} of the main text.
For the interfacial energy considered in this work, which does not depend on $\phi$ or $\nabla\phi$, we take the interface to expend no internal power on $\phitil$ and $\nabla\phitil$, that is, $\pi_\Gamma=0$ and $\bfk=\bfzero$.
Equation \eqref{app:red2} then reduces to $\bfxi\cdot\bfN=\zeta_{\patch}$ on the patch and $\zeta_{\partial\patch}=0$ on its edge.
Together with \eqref{app:red1}, these are the microforce balance \eqref{freezing-evol} and the microscopic traction condition \eqref{s2:microtraction} on all of $\partial\mathcal B$, where the main text writes $\zeta$ for both $\zeta$ and $\zeta_{\patch}$.

\subsection{Damage microforce balance}
The damage field $d$ enters the virtual power through its virtual rate $\tilde d$ and the gradient $\nabla\tilde d$, in the same way as $\phi$.
As in a general gradient-damage setting \citep{fremond1996damage}, the internal virtual power \eqref{s2:PintB} includes $\omega\,\tilde d+\boldsymbol{\varsigma}\cdot\nabla\tilde d$ in $\mathcal B$, with damage microforce $\omega$ and damage microstress $\boldsymbol{\varsigma}$, while the external virtual power \eqref{s2:PextB} includes $\eta\,\tilde d$ in $\mathcal B$ and a scalar microtraction $\eta_{\partial\mathcal B}\,\tilde d$ on $\partial\mathcal B$.
The interface carries no damage variable, so it expends no internal power on $\tilde d$ or $\nabla\tilde d$ on the patch.
Proceeding as for $\phitil$, we obtain
\begin{equation}
\Div\boldsymbol{\varsigma}-\omega+\eta=0\quad\text{in }\mathcal B,\qquad \boldsymbol{\varsigma}\cdot\bfN=\eta_{\partial\mathcal B}\quad\text{on }\partial\mathcal B,
\end{equation}
which are \eqref{s2:damagebalance} and \eqref{s2:damagetraction}; as for $\zeta$, the main text writes $\eta_{\partial\mathcal B}$ for the microtraction on both $\partial\mathcal B\setminus\patch_{\rm R}$ and $\patch_{\rm R}$.
In the local damage theory adopted in the specialization (\S\ref{s3:damage}), the free energy does not depend on $\nabla d$, so that $\boldsymbol{\varsigma}=\bfzero$ and $\eta_{\partial\mathcal B}=0$.
The balance then reduces to $\omega=\eta$ in $\mathcal B$, with no associated boundary condition.

\section{Global free-energy imbalance}\label{app:imbalance}
Suppose that the body force $\bfb_{\rm R}$, external microforces $\alpha$ and $\eta$, and microtractions $\zeta$ and $\eta_{\partial\mathcal B}$ vanish, and that the outer boundary $\partial\Omega$ is impermeable and either fixed or traction-free, so that no external power is expended on $\partial\Omega$.
Applying the power balance \eqref{pvp_balance} to the entire matrix $\Omega_m$ and all droplet interfaces yields
\begin{equation}\label{app:imb1}
\int_{\Omega_m}\big(\bfP:\dot\bfF+\pi\dot\phi+\bfxi\cdot\nabla\dot\phi+\omega\dot d+\boldsymbol{\varsigma}\cdot\nabla\dot d\big)\dVR+\sum_i\oint_{\Swall}\bSig_{\rm R}:\dot\bfF\dAR=\sum_i\oint_{\Swall}\bfg_{\rm R}\cdot\bfv\dAR.
\end{equation}
With the constitutive relations of \S\ref{s2:constitutive}, the bulk, interfacial, and droplet dissipations in \eqref{disspiation_inequality}, \eqref{disspiation_inequality_interface}, and \eqref{imbalance_droplet} take the explicit forms
\begin{equation}
\mathcal D=\nabla\mu\cdot\mathbf M\nabla\mu+Y\dot d,\qquad \mathcal D_\Gamma=L(\mu-p_i)^2,\qquad \mathcal D_i=0,
\end{equation}
so that the free-energy rates satisfy
\begin{align}
\dot\psi&=\bfP:\dot\bfF+\Big(\pi+\frac{\mu}{(1-\phi)^2}\Big)\dot\phi+\bfxi\cdot\nabla\dot\phi+\omega\dot d+\boldsymbol{\varsigma}\cdot\nabla\dot d-\nabla\mu\cdot\bfj-\mathcal D,\\
\dot\psi_\Gamma&=\bSig_{\rm R}:\dot\bfF+(\mu-p_i)\,\bfj\cdot\bfN-\mathcal D_\Gamma,\qquad
\dot\Psi_i=-\oint_{\Swall}\bfg_{\rm R}\cdot\bfv\dAR+\oint_{\Swall}p_i\,\bfj\cdot\bfN\dAR,
\end{align}
where $\mu_d=p_i$ by \eqref{droplet_results}.
Summing over $\Omega_m$, all interfaces, and all droplets and invoking \eqref{app:imb1}, the mechanical stress powers and interfacial work of $\bfg_{\rm R}$ cancel identically, leaving
\begin{equation}
\dot\Psi=\int_{\Omega_m}\big(\mu\,\dot m-\nabla\mu\cdot\bfj\big)\dVR+\sum_i\oint_{\Swall}\mu\,\bfj\cdot\bfN\dAR-\int_{\Omega_m}\mathcal D\dVR-\sum_i\oint_{\Swall}\mathcal D_\Gamma\dAR,
\end{equation}
with $\dot m=\dot\phi/(1-\phi)^2$.
By liquid conservation \eqref{mass_local}, $\mu\dot m-\nabla\mu\cdot\bfj=-\Div(\mu\bfj)$.
Integrating over $\Omega_m$ via the divergence theorem produces an integral over $\partial\Omega$ that vanishes by impermeability, together with an integral over the droplet interfaces (outward normal $\bfN$) that cancels the interfacial sum above, yielding \eqref{s2:imbalance}:
\begin{equation}
	\dot{\Psi} = -\int_{\Omega_m} \nabla\mu\cdot\mathbf{M}\nabla\mu\dVR -\int_{\Omega_m}Y\dot d\dVR - \sum_{i=1}^K\oint_{\Swall} L\big(\mu - p_i\big)^2\dAR  \leq 0 .
\end{equation}

\section{Sensitivity to the damage parameters}\label{app:sensitivity}
\begin{figure}[H]
\centering\includegraphics[width=\textwidth]{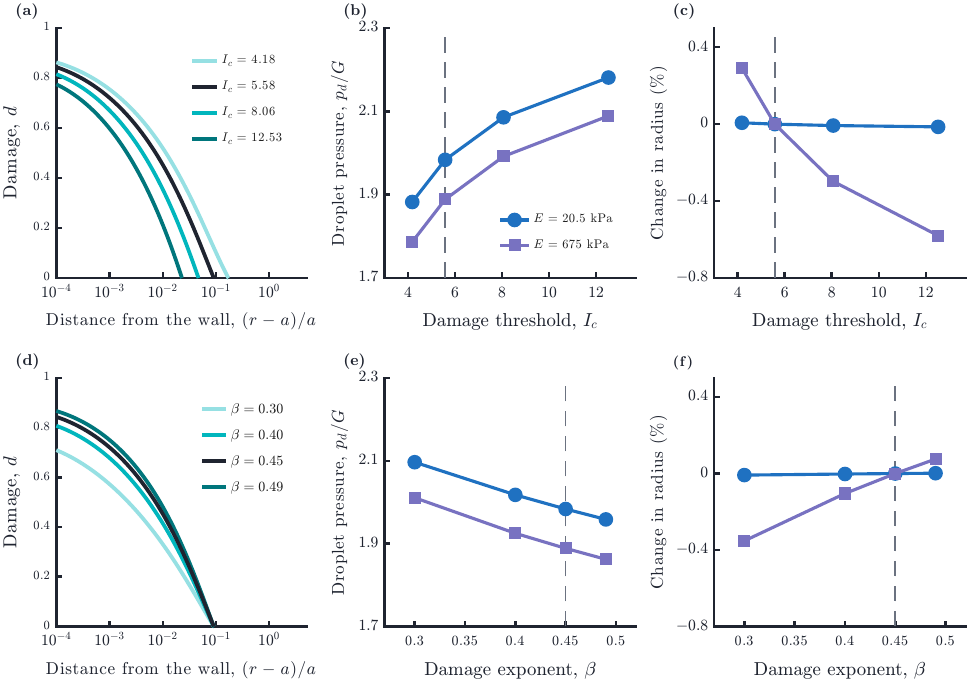}
\caption{Sensitivity of Case~I to $I_c$ (top, $\beta=0.45$) and $\beta$ (bottom, $I_c=5.58$). (a,d) Damage versus normalized distance from the droplet wall at equilibrium for $E=20.5$~kPa. (b,e) Equilibrium droplet pressure normalized by the dry shear modulus $G$. (c,f) Change of the final radius relative to its value at $I_c=5.58$ and $\beta=0.45$. Black curves in (a,d) and dashed lines mark the values used in the paper.}\label{fig:sensitivity}
\end{figure}

Figure~\ref{fig:sensitivity} shows how the choice of $I_c$ and $\beta$ in \eqref{damage_law} affects the results of Case~I. We vary one parameter at a time and keep all others as in Table~\ref{tab:matprops}, with the matrix initially saturated at $44\,^\circ$C ($\phi_0=0.03786$, $J_0=1.039$).
The threshold $I_c$ sets how far the damage extends from the droplet, while the exponent $\beta$ sets its severity within the damaged shell.
The equilibrium pressure changes by $-5\%$ to $+11\%$ over the ranges considered, and the droplet radius by at most $0.6\%$.
The predicted droplet sizes therefore do not depend on a precise choice of $I_c$ and $\beta$.

\section{Surface divergence of the referential surface stress}\label{app:surf}
For a constant interfacial energy $\psi_\Gamma=\gamma J_\Gamma$ with $J_\Gamma=J\lvert\bfF^{-\top}\bfN\rvert$, using the identities $\partial J/\partial\bfF=J\bfF^{-\top}$ and $\partial\lvert\bfF^{-\top}\bfN\rvert/\partial\bfF=-\lvert\bfF^{-\top}\bfN\rvert\,\bfn\otimes\bfF^{-1}\bfn$ (where $\bfn=\bfF^{-\top}\bfN/\lvert\bfF^{-\top}\bfN\rvert$) yields the referential surface stress
\begin{equation}
\bSig_{\rm R}=\pards{\psi_\Gamma}{\bfF}=\gamma J_\Gamma\left(\id-\bfn\otimes\bfn\right)\bfF^{-\top}.
\end{equation}
This tensor satisfies $\bSig_{\rm R}\bfN=\gamma J_\Gamma\lvert\bfF^{-\top}\bfN\rvert(\id-\bfn\otimes\bfn)\bfn=\bfzero$, in accordance with \eqref{s2:Sigman}.
Recognizing $\bSig_{\rm R}$ as the Piola pull-back of the isotropic spatial surface stress $\gamma(\id-\bfn\otimes\bfn)$, whose spatial surface divergence is $-\gamma(\operatorname{div}_s\bfn)\bfn=\gamma\kappa\bfn$ \citep{gurtin1975continuum}, the surface Piola identity \citep{steinmann2008boundary} directly gives $\Div_s\bSig_{\rm R}=J_\Gamma\,\gamma\kappa\,\bfn=\gamma\kappa\,J\bfF^{-\top}\bfN$, establishing \eqref{divsurf_special}.

\section{Weak form and discretization}\label{app:weak}
All three problems solve the same weak form.
Given the state at $t_n$ (denoted by superscript $n$), find $\bfchi$, $\varpi$, $\mu$, $\phi$ and $p_i$, $\bar V_i$ ($i=1,\dots,K$) at $t_{n+1}=t_n+\Delta t$ such that, for all test functions,
\begin{align}
&\int_{\Omega_m}\bfP:\nabla\delta\bfchi\,dV_{\rm R}
+\sum_i\oint_{\Swall}\Bigl[p_i\,J\bfF^{-\top}\bfN\cdot\delta\bfchi+\bSig_{\rm R}:\nabla\delta\bfchi\Bigr]dA_{\rm R}
-\int_{\partial\Omega_t}\bft_{\rm R}\cdot\delta\bfchi\,dA_{\rm R}=0,\label{w:mech}\\
&\int_{\Omega_m}\Bigl(J-\frac{1}{1-\phi}\Bigr)\delta\varpi\,dV_{\rm R}=0,\label{w:swell}\\
&\int_{\Omega_m}\Bigl(\frac{m-m^n}{\Delta t}\,\delta\mu+M_0J\bfC^{-1}\nabla\mu\cdot\nabla\delta\mu\Bigr)dV_{\rm R}
+\sum_i\oint_{\Swall}L\,(\mu-p_i)\,\delta\mu\,dA_{\rm R}=0,\label{w:flux}\\
&\int_{\Omega_m}\Bigl(\mu-\varpi-\frac{k_BT}{\nu}\bigl[\ln\phi+(1-\phi)+\chi(1-\phi)^2\bigr]\Bigr)\delta\phi\,dV_{\rm R}=0,\label{w:mu}\\
&\bar V_i+\frac13\oint_{\Swall}\bfchi\cdot J\bfF^{-\top}\bfN\,dA_{\rm R}=0,\label{w:vol}\\
&\frac{\bar V_i-\bar V_i^{\,n}}{\Delta t}-\oint_{\Swall}L\,(\mu-p_i)\,dA_{\rm R}=0,\label{w:drop}
\end{align}
with
\begin{equation}
\bfP=(1-d)G\bigl(\bfF-\bfF^{-\top}\bigr)-J\varpi\,\bfF^{-\top},\quad
\varpi=-\frac{q+(1-d)G}{J},\quad
m=\frac{\phi}{1-\phi},
\end{equation}
\begin{equation}
1-d=\Bigl(\frac{I_c}{\max(\mathcal H^n,\operatorname{tr}\bfC)}\Bigr)^{\beta},\qquad \mathcal H^{n+1}=\max(\mathcal H^n,\operatorname{tr}\bfC)\ \text{stored when the step is accepted.}
\end{equation}
Here $\bfN$ points into the droplet, $\bSig_{\rm R}$ is the referential surface stress given in \ref{app:surf}, and $\bft_{\rm R}$ is the dead traction per unit reference area applied on the loaded part $\partial\Omega_t$ of the outer boundary. 
The outer boundary is impermeable.
Equations \eqref{w:mech}--\eqref{w:drop} are the weak forms of \eqref{sp:mech}--\eqref{sp:vol} under backward Euler, without body force; $p_i$ is the multiplier of \eqref{w:vol}, and $\varpi$ the multiplier of \eqref{w:swell}.
In the axisymmetric problems we interpolate $\hat\varpi=\varpi-\varpi_0$, where $\varpi_0=G(J_0^{2/3}-1)/J_0$ is the value of $\varpi$ in the stress-free matrix swollen uniformly to $J_0$. 
Since $\varpi_0$ depends on $G$, $\varpi$ jumps across the bond of the composite-stiffness matrix, whereas $\hat\varpi$ is taken to be continuous there. 
The discretizations are listed in Table~\ref{tab:discretization}, where $u$ is the radial displacement and $\hat{\mathbf u}$ is the displacement measured from the intermediate configuration (\ref{app:numerics}).
Each step is solved for all unknowns together by Newton's method with a direct linear solver; the step size follows the target change per step of Table~\ref{tab:discretization}, and a step that exceeds twice the target is repeated with a smaller step.

\begin{table}[h]
\centering\small
\caption{Discretization of \eqref{w:mech}--\eqref{w:drop}.}\label{tab:discretization}
\begin{tabular}{p{0.20\textwidth}p{0.29\textwidth}p{0.41\textwidth}}
\hline
& Unloaded single droplet & Loaded single droplet and composite-stiffness matrix\\
\hline
Mesh & reference configuration; 4000 line elements graded geometrically from the wall & intermediate configuration (\ref{app:numerics}); six-node triangles\\
Interpolation & $u$: quadratic; $\varpi,\mu,\phi$: linear & $\hat{\mathbf u}$: quadratic; $\hat\varpi,\mu,\phi$: linear\\
$\mathcal H$ stored at & quadrature points & quadrature points and a material grid around each droplet\\
Target change per step & $0.02$ in $d$ & $0.25\%$ in $a_i$\\
\hline
\end{tabular}
\end{table}

\section{Intermediate configuration of the axisymmetric problems}\label{app:numerics}
Here we detail the intermediate configuration introduced in \S\ref{benchmarking}.
Each droplet $i$ is seeded at $t=0$ as a sphere of radius $r_0=\gamma/(E/3)$ centered at $\mathbf c_i$ in the matrix swollen uniformly to $J_0$.
The motion is composed of a uniform swelling, an analytical map, and a computed displacement $\hat{\mathbf u}$:
\begin{equation}
\bfX\;\mapsto\;\mathbf X_{\rm s}=J_0^{1/3}\bfX\;\mapsto\;\mathbf y=\boldsymbol\chi_{\odot}(\mathbf X_{\rm s})\;\mapsto\;\mathbf x=\mathbf y+\hat{\mathbf u}(\mathbf y),\qquad
\bfF=J_0^{1/3}\,\hat\bfF\,\bfF_{\odot},\quad
\bfF_{\odot}=\frac{\partial\mathbf y}{\partial\mathbf X_{\rm s}},\quad
\hat\bfF=\id+\nabla_{\mathbf y}\hat{\mathbf u}.
\end{equation}

\paragraph{Map.}
Around droplet $i$ the map is radial and takes $R=|\mathbf X_{\rm s}-\mathbf c_i|$ to $r=|\mathbf y-\mathbf c_i|$. We prescribe its inverse,
\begin{equation}
R(r)=r-b(s)\bigl[r-(r^3-\bar a_i^{\,3}+r_0^3)^{1/3}\bigr],\qquad
s=\frac{r-R_1}{R_2-R_1},\qquad
b(s)=1-s^3(10-15s+6s^2),
\end{equation}
with $b=1$ for $s<0$ and $b=0$ for $s>1$; $R_1$ and $R_2$ are the inner and outer radii of the blending zone.
For $r<R_1$ this is the isochoric expansion that carries the nucleus surface $R=r_0$ onto the sphere $r=\bar a_i$; for $r>R_2$ it is the identity.
Its gradient is
\begin{equation}
\bfF_{\odot}=\lambda_{\odot\theta}\id+(\lambda_{\odot r}-\lambda_{\odot\theta})\,\mathbf e_r\otimes\mathbf e_r,\qquad
\lambda_{\odot\theta}=\frac rR,\quad \lambda_{\odot r}=\Bigl(\frac{dR}{dr}\Bigr)^{-1},\quad J_{\odot}=\lambda_{\odot r}\lambda_{\odot\theta}^2 .
\end{equation}
Here $\mathbf e_r$ is the radial unit vector from $\mathbf c_i$. We take $R_1=R_2/2$, with $R_2=0.95\,R_b$ in the loaded cell of radius $R_b$ and $R_2=0.95\min(h_i/2,R_c)$ in the composite-stiffness matrix, where $R_c$ is the column radius and $h_i$ is the length of column per droplet on the side of droplet $i$.
The maps of neighboring droplets therefore do not overlap, and the map is the identity on the outer boundaries and on the bond.

\paragraph{Transformed equations.}
The integrals of \eqref{w:mech}--\eqref{w:drop} are evaluated on $\Omega_{\odot}=\boldsymbol\chi_{\odot}(J_0^{1/3}\Omega_m)$ through
\begin{equation}
\begin{gathered}
dV_{\rm R}=\frac{dV_{\odot}}{J_0J_{\odot}},\qquad
\nabla f=J_0^{1/3}\bfF_{\odot}^{\top}\nabla_{\mathbf y}f,\\
J\bfF^{-\top}\bfN\,dA_{\rm R}=\hat J\hat\bfF^{-\top}\bfN_{\odot}\,dA_{\odot},\qquad
dA_{\rm R}=J_0^{-2/3}\Bigl(\frac{r_0}{\bar a_i}\Bigr)^{2}dA_{\odot}\ \ \text{on the wall of droplet } i,
\end{gathered}
\end{equation}
where $\hat J=\det\hat\bfF$ and $\bfN_{\odot}$ is the unit normal to the wall $r=\bar a_i$, pointing into the droplet.
The bulk terms of \eqref{w:mech} and \eqref{w:flux} become
\begin{equation}
\begin{aligned}
\bfP:\nabla\delta\bfchi\,dV_{\rm R}&=J_0^{-2/3}J_{\odot}^{-1}\,\bfP\,\bfF_{\odot}^{\top}:\nabla_{\mathbf y}\delta\hat{\mathbf u}\,dV_{\odot},\\
M_0J\bfC^{-1}\nabla\mu\cdot\nabla\delta\mu\,dV_{\rm R}&=M_0\,\hat J\,\hat\bfF^{-\top}\nabla_{\mathbf y}\mu\cdot\hat\bfF^{-\top}\nabla_{\mathbf y}\delta\mu\,dV_{\odot},
\end{aligned}
\end{equation}
with $\bfP$, $J$, and $\operatorname{tr}\bfC$ evaluated from the full deformation gradient $\bfF$.
Equation \eqref{w:mu} is a pointwise relation and is integrated with $dV_{\odot}$ in place of $dV_{\rm R}$.
Because the map is the identity on the outer boundaries, the dead traction is applied directly per unit area of the swollen matrix.

\begin{figure}[h]
\centering\includegraphics[width=\textwidth]{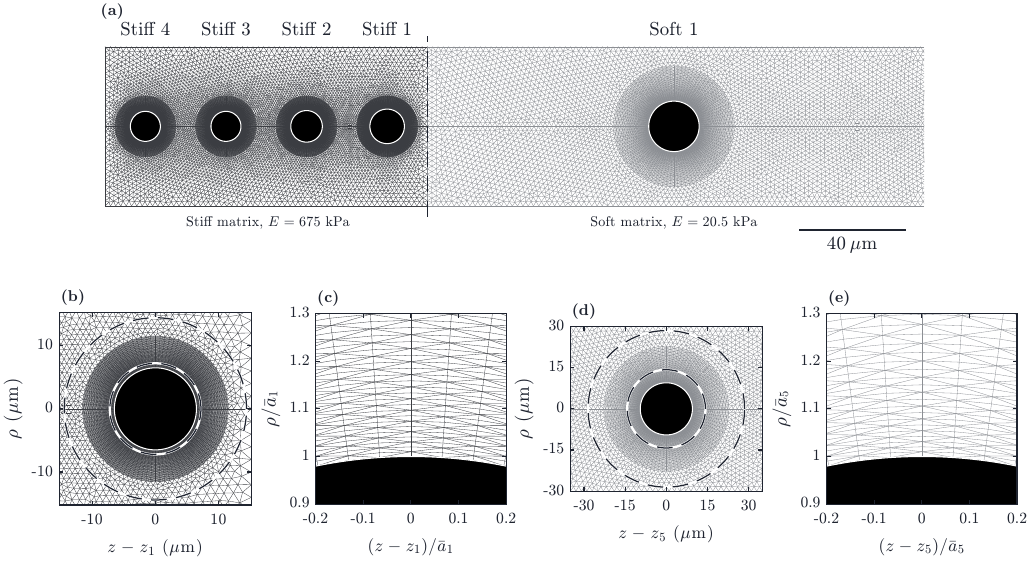}
\caption{Finite-element mesh of the unloaded composite-stiffness column in the intermediate configuration, when the stiff droplet nearest the interface is close to its maximum size ($t\approx1.16\times10^4\,\mu\mathrm{m}^2/D$). The computed half of the section is mirrored about the axis. (a) Stiff side and the nearest soft droplet (there are 4 soft droplets in total). (b,d) Graded block around the droplet nearest the interface on the stiff and soft sides; the map is blended to the identity between the dashed circles. (c,e) Close-ups of the mesh at the droplet wall. Here $z$ and $\rho$ are the axial and radial coordinates, and $z_1$, $\bar a_1$ and $z_5$, $\bar a_5$ are the center and the map radius of the stiff and the soft droplet shown.}\label{fig:mesh}
\end{figure}

\paragraph{Mesh.}
Each droplet is surrounded by a polar block of $48$ layers, graded geometrically from a first layer of thickness $0.01\,\bar a_i$, with $48$ divisions along the half circle.
Elsewhere the mesh is unstructured with element size $2\,\mu$m, generated with \texttt{Gmsh} \citep{geuzaine2009gmsh}.
The loaded single droplet, computed on a quarter of the meridian plane, has $2726$ elements, and the column has $56{,}849$ (Fig.~\ref{fig:mesh}).

\paragraph{Update of the map.}
When $|a_i/\bar a_i-1|>0.05$ at the end of a step, we reset $\bar a_i\leftarrow a_i$ and move the nodes of the polar block to the new layers without changing the connectivity.
A node now at $\mathbf y'$ belongs to the material point $\mathbf X_{\rm s}=\boldsymbol\chi_{\odot}'^{-1}(\mathbf y')$, which sat at $\mathbf y=\boldsymbol\chi_{\odot}(\mathbf X_{\rm s})$ before the update.
Its current position and its fields must not change, so that
\begin{equation}
\hat{\mathbf u}'(\mathbf y')=\mathbf y+\hat{\mathbf u}(\mathbf y)-\mathbf y',\qquad f'(\mathbf y')=f(\mathbf y)\quad(f=\hat\varpi,\ \mu,\ \phi).
\end{equation}
The history $\mathcal H$ is stored at the quadrature points and also on a fixed material grid around each droplet ($240\times96$ points in $\ln R$ and the polar angle over the half circle), from which its values at the new quadrature points are interpolated.
Over a complete computation, the interpolation of $\phi$ changes the total liquid volume by less than $0.05\%$.

\bibliography{references_MoM_PhaseSeparation}

\end{document}